\documentclass{article}

\usepackage{arxiv}

\usepackage[utf8]{inputenc}
\usepackage[T1]{fontenc}
\usepackage{amsmath}
\usepackage{amssymb}
\usepackage{bm}
\usepackage{xcolor}
\usepackage{hyperref}
\usepackage{url}
\usepackage{booktabs}
\usepackage{amsfonts}
\usepackage{nicefrac}
\usepackage{microtype}
\usepackage{cleveref}
\usepackage{graphicx}
\usepackage{placeins}
\usepackage[numbers,sort&compress]{natbib}
\usepackage{doi}
\usepackage[normalem]{ulem}

\title{Data-driven nonlinear model predictive control\\ of a cylinder wake\\ via manifold learning and sparse identification}

\newif\ifuniqueAffiliation

\ifuniqueAffiliation
\author{Keita Nakamura}
\else
\usepackage{authblk}

\newbox{\orcid}\sbox{\orcid}{\includegraphics[scale=0.06]{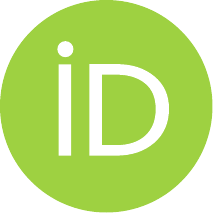}}
\author[1]{%
	\href{https://orcid.org/0009-0009-7098-2269}
	{\usebox{\orcid}\hspace{1mm}Keita Nakamura}
	\thanks{Corresponding author: \texttt{keita.n\_0925@keio.jp}}%
}
\author[1]{
	\href{https://orcid.org/0009-0003-0532-0732}
	{\usebox{\orcid}\hspace{1mm}Ryuto Saeki}
}
\author[1]{
	\href{https://orcid.org/0009-0008-1143-5823}
	{\usebox{\orcid}\hspace{1mm}Itsuki Takarabe}
}
\author[2]{
	\href{https://orcid.org/0000-0003-3554-8933}
	{\usebox{\orcid}\hspace{1mm}Toshiyuki Ohtsuka}
}
\author[1]{
	\href{https://orcid.org/0000-0003-4805-238X}
	{\usebox{\orcid}\hspace{1mm}Koji Fukagata}
}
\affil[1]{Department of Mechanical Engineering, Keio University, Hiyoshi 3-14-1, Kohoku-ku, Yokohama 223-8522, Japan}
\affil[2]{Graduate School of Informatics, Kyoto University, Yoshida-honmachi 36-1, Sakyo-ku, Kyoto 606-8501, Japan}
\fi

\renewcommand{\shorttitle}{Data-driven NMPC of a cylinder wake}

\hypersetup{
pdftitle={Data-driven nonlinear model predictive control of a cylinder wake via manifold learning and sparse identification},
pdfsubject={physics.flu-dyn},
pdfauthor={Keita Nakamura, Ryuto Saeki, Itsuki Takarabe, Toshiyuki Ohtsuka, Koji Fukagata},
pdfkeywords={Flow control, Model predictive control, Manifold learning, Sparse identification, Reduced-order modeling, Cylinder wake},
colorlinks=true,
linkcolor=blue!60!black,
citecolor=blue!60!black,
urlcolor=blue!60!black,
}

\begin{document}
\maketitle

\begin{abstract}
Active flow control can improve aerodynamic performance and reduce energy consumption, but the high dimensionality and strong nonlinearity of fluid flows make the design of control laws difficult.
This study proposes a data-driven control framework that combines Isomap, sparse identification of nonlinear dynamics with control (SINDYc), and nonlinear model predictive control (NMPC).
The framework is applied to the two-dimensional flow around a circular cylinder at the Reynolds number of $100$, controlled by blowing and suction from a pair of slots on the cylinder surface.
Velocity fields obtained by direct numerical simulation (DNS) under a multisine input are embedded into a two-dimensional latent space by Isomap, with the control input included in the distance metric.
In this latent space, the vortex shedding is represented as a nearly circular trajectory, and states with lower drag lie closer to the origin.
Using adaptive Lasso and least-squares refitting, SINDYc selects a linear model.
Feedback control based on this model reduces the time-averaged drag coefficient by $11.7\%$, compared with $6.6\%$ for a previous approach based on a linear system extraction autoencoder and a linear quadratic regulator (Ishize et al., Int.\ J.\ Numer.\ Methods Heat Fluid Flow {\bf 34} (2024), 3253--3277).
The flow statistics show that the control reduces the drag by suppressing the vortex shedding.
The framework is then extended to a nonlinear Stuart--Landau model identified from an enlarged dataset.
The nonlinear model reaches a minimum drag comparable to that of the linear model in less than half the time.
However, the drag subsequently increases again, and the amplitude-dependent frequency predicted by the model is not observed in the controlled flow.
These results suggest that the dynamics of the controlled flow cannot be fully identified from data obtained before control, and that a framework for updating the model during control is needed.
\end{abstract}


\section{Introduction}
\label{sec:intro}
Flow control is important in a wide range of engineering applications, such as improving aerodynamic performance, reducing energy consumption, enhancing mixing, and suppressing undesirable fluctuations.
To reveal the detailed structure of such flows, high-resolution numerical simulations and experimental measurements have been widely employed, e.g., direct numerical simulation (DNS)~\citep{DNS}, large-eddy simulation~\citep{LES}, and particle image velocimetry~\citep{PIV}.
Active flow control techniques, including blowing and suction, wall deformation, and wall oscillation, have also been studied for drag reduction and other purposes~\citep{Choi1994active,Kim2007linear,Kasagi2009MEMS,Fukagata2024review}.
However, the high dimensionality and strong nonlinearity of fluid flows make the design of control laws difficult.

Reduced-order modeling (ROM), which extracts the essential dynamics of a flow from high-dimensional data, is a common approach to the problem of high dimensionality.
Classical methods, such as proper orthogonal decomposition (POD)~\citep{POD} and dynamic mode decomposition (DMD)~\citep{DMD}, have been applied to various flows.
For example, \citet{wei2009} constructed low-dimensional models of a temporally evolving free shear layer by combining POD with Galerkin projection, and \citet{Sayadi2014} analyzed near-wall coherent structures in a transitional boundary layer using DMD.
These methods provide physically interpretable low-dimensional representations of coherent structures.
However, because they rely on projection onto linear subspaces, many modes are required to represent flows with strong nonlinearity.

To address nonlinearity, nonlinear dimensionality reduction methods have been increasingly used.
These methods can be divided mainly into neural-network-based methods and manifold learning methods.
Neural-network-based methods learn low-dimensional representations of the features underlying high-dimensional data.
Because neural networks can approximate nonlinear mappings from high-dimensional data, they are powerful tools for data-driven analysis, modeling, and control~\citep{Brenner2019,Brunton2020,Vinuesa2024,Fukagata2025,Fukami_Fukagata_2026}.
Their applications in fluid mechanics include state estimation~\citep{Fukami2019resol,Maulik2020,Yousif2022}, turbulence modeling~\citep{Ling2016,Gamahara2017,Duraisamy2019}, reduced-order modeling~\citep{Milano2002,Maulik2020,Taira2020,Jesus2023}, and flow control~\citep{Rabault2019}.
Among them, autoencoders (AEs) are a promising choice for high-dimensional flow data.
An AE is an unsupervised (or self-supervised) neural network with a bottleneck structure, which extracts low-dimensional features from large flow datasets.
Nonlinear activation functions enable AEs to extract nonlinear manifold structures and to compress flow fields into fewer variables than linear methods.
Manifold learning methods, on the other hand, assume that data distributed in a high-dimensional space lie on an intrinsically low-dimensional nonlinear manifold, and seek a low-dimensional representation that preserves the geometric structure of the data.
Representative methods include locally linear embedding, kernel principal component analysis, Laplacian eigenmaps, and Isomap.
\citet{Csala2022} applied these manifold learning methods and AEs to fluid flow data, compared them with POD, and demonstrated their usefulness for ROM.

Dimensionality reduction is particularly important for flow control, because existing control theories usually assume low-dimensional systems and are difficult to apply directly to high-dimensional flows.
If a control law can be designed in a low-dimensional latent space, the difficulty arising from high dimensionality can be overcome.
For example, \citet{Ishize2024} applied a linear system extraction autoencoder, which extracts the latent dynamics of a flow as a linear system, and demonstrated the effectiveness of a feedback control law designed by the linear quadratic regulator (LQR)~\citep{Anderson2007}.
Because this method relies on the extracted linear system, however, its application is limited to flows whose latent dynamics can be described by a linear system.
In contrast, general nonlinear dimensionality reduction methods, which do not impose linear latent dynamics, may yield latent variables governed by nonlinear dynamics.
Designing control laws for such latent variables with existing linear control theory remains difficult.

In the present study, a small number of latent variables obtained by nonlinear dimensionality reduction are described as a nonlinear system, and a control law is designed while the nonlinearity of the model is retained.
Specifically, Isomap~\citep{Tenenbaum2000} is used for nonlinear dimensionality reduction, and sparse identification of nonlinear dynamics with control (SINDYc)~\citep{Brunton2016b} is used to identify a model of the resulting latent variables.
A control law is then derived directly from the identified nonlinear system by nonlinear model predictive control (NMPC)~\citep{Katayama2020}.
Isomap is a manifold learning method that approximates geodesic distances from local neighborhoods, and is good at preserving the global structure of the manifold underlying high-dimensional data.
Since Isomap requires no iterative training, its computational cost remains relatively low, which is advantageous for designing control laws aimed at real-time control.
As a data-driven regression method based on sparse and symbolic regression, SINDYc gives explicit governing equations for the latent dynamics.
For example, \citet{Fukami2021} derived governing equations in a latent space by combining an AE based on convolutional neural networks~\citep{LeCun1998} with sparse identification of nonlinear dynamics (SINDy)~\citep{Brunton2016a}.
In NMPC, the state is predicted over a finite horizon with a nonlinear model, and the control input is determined by repeatedly solving an optimization problem that minimizes a cost function over the prediction horizon.
Unlike LQR, NMPC does not require linearization, and the nonlinear dynamics identified by SINDYc can be used directly as the prediction model.
The combination of Isomap, SINDYc, and NMPC enables the control of high-dimensional flows using only a few latent variables while retaining the nonlinearity of the flow.
The proposed framework is applied to the two-dimensional flow around a circular cylinder at a Reynolds number of ${\rm Re}_D=100$, and its control performance is evaluated by DNS.
The flow is controlled by blowing and suction from slots located at $\theta=110^\circ$ from the front stagnation point.

The remainder of this paper is organized as follows.
Section~\ref{sec:method} describes the DNS used to generate the training data and to evaluate the control laws, the Isomap and SINDYc algorithms, the control design based on NMPC, and the extension to a nonlinear model.
Section~\ref{sec:results} presents the results and discussion of the dimensionality reduction of the flow fields, the identification of the latent dynamics, and the control based on the identified linear and nonlinear models.
Finally, conclusions are drawn in Section~\ref{sec:conclusions}.

\section{Methodology}
\label{sec:method}
The proposed framework consists of two parts: identification of the latent dynamics from training data, and feedback control based on the identified model.
This section describes the DNS, Isomap for dimensionality reduction, SINDYc for identifying the latent dynamics, NMPC for designing the control law, and the implementation of the feedback control.
The extension to a nonlinear model is described at the end of this section.

\subsection{Direct numerical simulation}
\label{sec:dns}
\begin{figure}[b]
	\centering
	\includegraphics[width=0.95\textwidth]{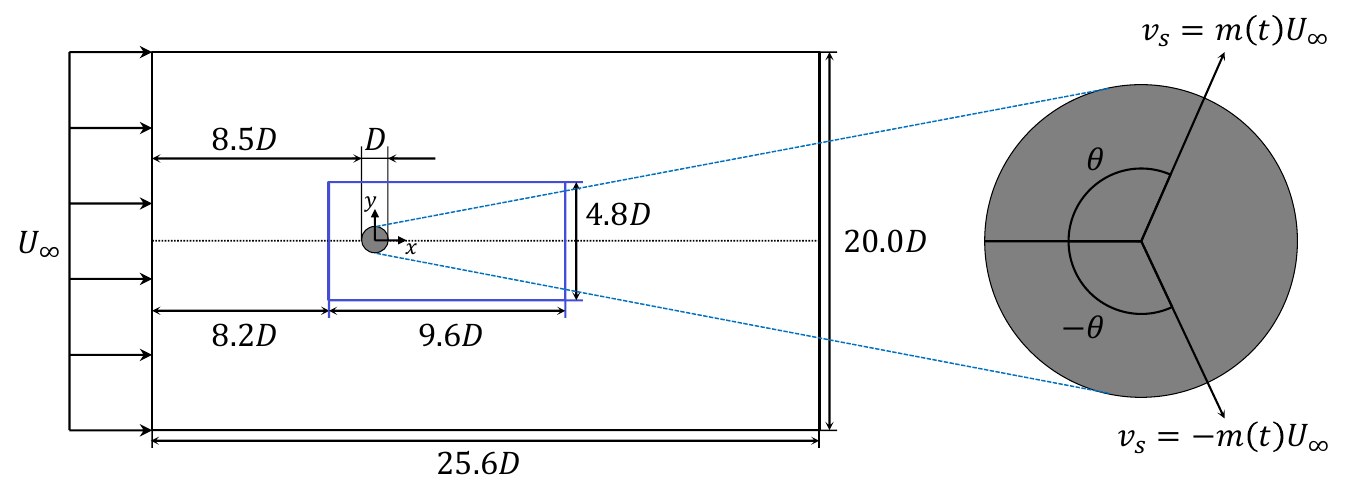}
	\caption{Computational setup for DNS. Left: computational domain, where the blue box indicates the subdomain extracted for the datasets. Right: close-up of the cylinder, showing the pair of blowing/suction slots at $\theta=110^\circ$ from the front stagnation point.}
	\label{fig:DNS}
\end{figure}

\begin{figure}[t]
	\centering
	\includegraphics[width=0.9\textwidth]{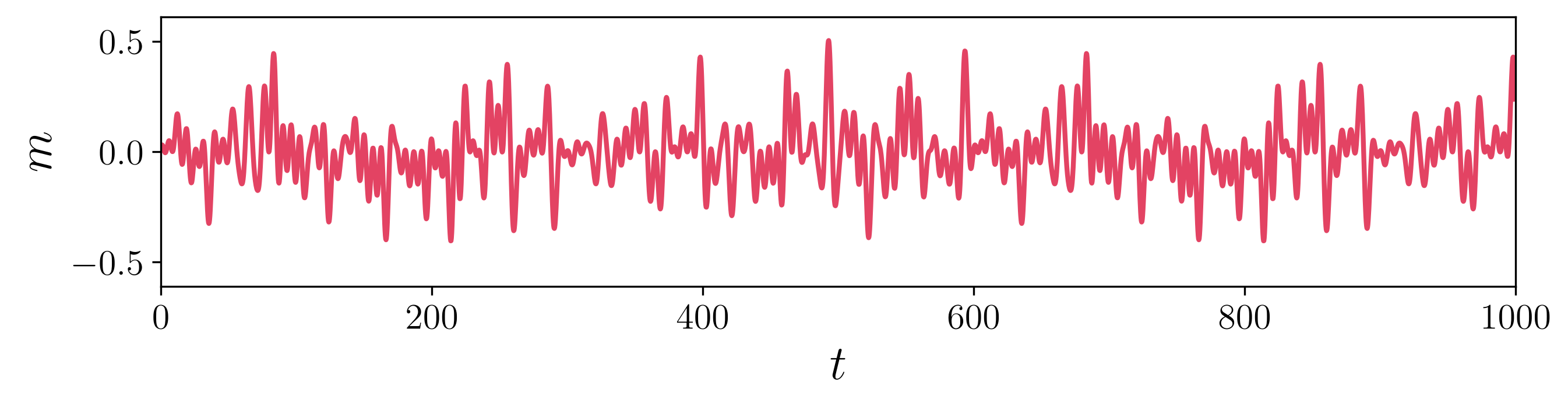}
	\caption{Time variation of the multisine input $m(t)$ used for the dimensionality reduction and the identification of the latent dynamics ($N_{\rm ms}=100$, $\hat m_k=0.1$, $f_0 = f/100$).}
	\label{fig:multisine}
\end{figure}
In this study, DNS is used both to generate the velocity field data for identifying the latent dynamics and to evaluate the designed control laws.
We consider the two-dimensional flow around a single circular cylinder at ${\rm Re}_D=100$.
The governing equations are the incompressible continuity and Navier--Stokes equations,
\begin{align}
	\label{eq:NS1}
	& {\bm \nabla} \cdot {\bm u}=0, \\
	\label{eq:NS2}
	& \frac{\partial {\bm u}}{\partial t}=-{\bm \nabla} \cdot ({\bm u}{\bm u})-{\bm \nabla} p + \frac{1}{{\rm Re}_D} \nabla^2 {\bm u},
\end{align}
where ${\bm u}=(u, v)$ is the velocity and $p$ is the pressure.
All quantities are nondimensionalized by the fluid density $\rho^*$, the cylinder diameter $D^*$, and the uniform inflow velocity $U^*_\infty$, where $(\cdot)^*$ denotes dimensional quantities.
The Reynolds number is defined as ${\rm Re}_D=U^*_\infty D^*/\nu^*$, where $\nu^*$ is the kinematic viscosity.
Equations~\eqref{eq:NS1} and \eqref{eq:NS2} are solved by DNS based on the second-order central finite difference method, and the no-slip condition on the cylinder surface is imposed by the ghost-cell immersed boundary method~\citep{Kor2017}.

As shown on the left of Fig.~\ref{fig:DNS}, the computational domain is $(L_x\times L_y)=(25.6D\times 20D)$, discretized with $(N_x \times N_y)=(1024 \times 800)$ uniform grid points.
The cylinder center is located $9D$ downstream of the inlet.
The time step is $\Delta t_{\rm DNS}=2.5\times10^{-3}$.
A uniform velocity $U_{\infty}$ is imposed at the inlet, a convective outflow condition at the outlet, and a slip condition at the upper and lower boundaries.
For the uncontrolled flow, the mean drag coefficient is $\overline{C}_D=1.36$ and the Strouhal number is ${\rm St}=0.171$.

As shown on the right of Fig.~\ref{fig:DNS}, a pair of blowing and suction slots is placed symmetrically at $\theta=110^\circ$, following \citet{Park1994} and \citet{Ishize2024}, where $\theta$ is the angle from the front stagnation point.
This location is close to the separation point of the uncontrolled flow at ${\rm Re}_D=100$, which is located at approximately $\theta=117^\circ$~\citep{Wu2004}.
The control velocity is imposed in the radial direction, and its value at the slot center is $v_{s}(t) = m(t)U_{\infty}$, where $m(t)$ is the nondimensional blowing/suction intensity.
Within each slot, the velocity follows a Gaussian distribution centered at the slot center, and its magnitude decreases to $1\%$ of the peak value at $\pm25^\circ$ from the center.
A positive $m(t)$ corresponds to blowing from the upper slot and suction from the lower slot, whereas a negative $m(t)$ corresponds to the opposite.

The latent dynamics need to be identified from a training dataset before the feedback control is performed.
\citet{Ishize2024} identified the control matrix from flow fields with constant blowing and suction at several fixed intensities.
In contrast, the present study uses a multisine input~\citep{Vaes2016}.
A multisine signal is the sum of sinusoids with different frequencies, and the resulting training data contain the response of the flow over a wide range of forcing frequencies.
The blowing/suction intensity is given by
\begin{equation}
	m(t) = \frac{2}{\sqrt{N_{\rm ms}}} \sum_{k=1}^{N_{\rm ms}}\hat m_{k}\cos(2\pi kf_0t + \phi_{k}),
	\label{eq:multisine}
\end{equation}
where $N_{\rm ms}$ is the number of frequency components, $\hat m_k$ is the amplitude of the $k$-th component, $f_0$ is the base frequency, and $\phi_k$ is a random phase uniformly distributed in $[0, 2\pi)$.
We set $N_{\rm ms}=100$, $\hat m_k=0.1$ for all components, and $f_0=f/100$, where $f$ is the vortex shedding frequency of the uncontrolled flow.

The training data are extracted from the subdomain indicated by the blue box in Fig.~\ref{fig:DNS}.
The subdomain has a size of $(L_{x,{\rm data}}\times L_{y,{\rm data}})=(9.6D\times4.8D)$ with $(N_{x,{\rm data}}\times N_{y,{\rm data}})=(384\times192)$ grid points, and the velocity field is sampled at intervals of $\Delta t_{\rm data}=2.5\times10^{-1}$.
Figure~\ref{fig:multisine} shows the multisine input used to generate the training data.
A total of $4000$ snapshots of the flow disturbed by the multisine blowing and suction are used to identify the latent dynamics.

\subsection{Isomap}
\label{sec:isomap}
Isomap is a manifold learning method that extends multidimensional scaling (MDS) by approximating geodesic distances from local neighborhoods.
This approach captures the nonlinear manifold structure of high-dimensional data.
In addition, unlike neural networks, Isomap requires no iterative training, and its computational cost is low.

\begin{figure}[t]
	\centering
	\includegraphics[width=\textwidth]{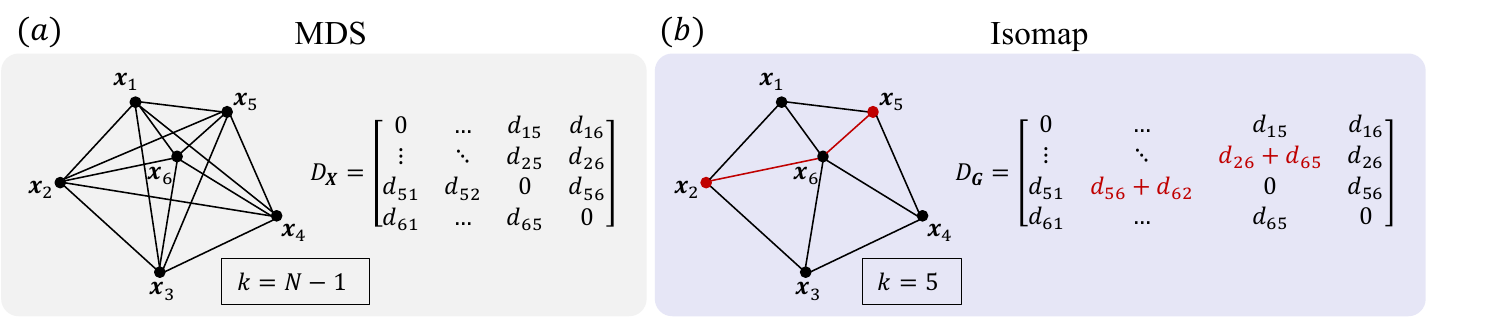}
	\caption{Computation of the distance matrices in ($a$) MDS (${\bm D}_{\bm X}$) and ($b$) Isomap (${\bm D}_{\bm G}$). Only a subset of the $N$ data points and their connections is shown for clarity.}
	\label{fig:Isomap}
\end{figure}

The difference between MDS and Isomap lies in the distances used for the low-dimensional embedding.
While MDS uses the Euclidean distances between all pairs of data points, Isomap uses geodesic distances approximated by shortest paths on a neighborhood graph.
Figure~\ref{fig:Isomap} compares the computation of the distance matrices in MDS and Isomap.
Each point in Fig.~\ref{fig:Isomap} is a velocity field vector ${\bm x}_i\in{\mathbb R}^P$, and $N$ such vectors arranged in time form the matrix ${\bm X}\in{\mathbb R}^{N\times P}$.
The distance matrix is computed from the Euclidean distance between ${\bm x}_i$ and ${\bm x}_j$, i.e., the $i$-th and $j$-th rows of ${\bm X}$:
\begin{equation}
	\label{eq:Euclidean}
	d_{\bm X}({\bm x}_i,{\bm x}_j) = \bigl\|{\bm x}_i-{\bm x}_j\bigr\|_2.
\end{equation}
Computing this distance for all $i,j=1,\dots,N$ gives the distance matrix ${\bm D}_{\bm X}\in{\mathbb R}^{N\times N}$, which contains the distances between all pairs of data points.
In MDS, ${\bm D}_{\bm X}$ is directly used for the low-dimensional embedding described below.
Isomap, in contrast, uses the shortest-path distance matrix ${\bm D}_{\bm G}$, which approximates the geodesic distances using ${\bm D}_{\bm X}$.
First, for each $i=1,\dots,N$, the set of the $k$ nearest points of ${\bm x}_i$ is denoted by ${\mathcal N}^k_{\bm X}({\bm x}_i)$.
If ${\bm x}_j\in {\mathcal N}^k_{\bm X}({\bm x}_i)$, the points ${\bm x}_i$ and ${\bm x}_j$ are connected by an edge with weight $d_{\bm X}({\bm x}_i,{\bm x}_j)$; these edges form the neighborhood graph ${\bm G}$.
Next, the shortest-path distances $d_{\bm G}({\bm x}_i,{\bm x}_j)$ between the vertices of ${\bm G}$ are computed for all $i,j=1,\dots,N$ by Floyd's algorithm~\citep{Floyd1962}, which gives the shortest-path distance matrix ${\bm D}_{\bm G}\in{\mathbb R}^{N\times N}$.

From ${\bm D}_{\bm X}$ (MDS) or ${\bm D}_{\bm G}$ (Isomap), the embedding ${\bm \varGamma}\in{\mathbb R}^{N\times p}$ into a $p$-dimensional space is obtained.
This dimensionality reduction is equivalent to the minimization problem
\begin{equation}
	\label{eq:loss_function}
	\bm{\varGamma} = \arg\min_{\bm{\varGamma}} \bigl\|{\bm{\varGamma}}{\bm{\varGamma}}^{\mathsf T}-\bm{K}\bigr\|^2_F,
\end{equation}
where ${\bm K}=-\frac{1}{2} {\bm H}^{\mathsf T}({\bm D}_{\bm G}\odot{\bm D}_{\bm G}){\bm H}$ is the Gram matrix of the data, and ${\bm H}={\bm I}_{N}-(1/N){\bm 1}_N{\bm 1}_N^{\mathsf T}$ is the centering matrix.
Here, ${\bm I}_N$ is the $N\times N$ identity matrix, ${\bm 1}_N$ is the $N$-dimensional vector of ones, $\odot$ denotes the Hadamard product, and $\| \cdot \|_F$ denotes the Frobenius norm.
For MDS, ${\bm D}_{\bm G}$ is replaced by ${\bm D}_{\bm X}$.
The solution of Eq.~\eqref{eq:loss_function} is given by the eigenvectors of ${\bm K}$ corresponding to its $p$ largest eigenvalues.
With the eigendecomposition ${\bm K}={\bm V}{\bm \varLambda}{\bm V}^{\mathsf T}$, the embedding is written as $\bm \varGamma={\bm V}_p{\bm \varLambda}_p^{1/2}$, where ${\bm V}_p$ and ${\bm \varLambda}_p$ contain the $p$ leading eigenvectors and eigenvalues, respectively.

In this study, the Isomap model is constructed from the training data using the \texttt{fit\_transform} method implemented in scikit-learn.
Standard Isomap gives the embedding coordinates only for the data used to construct the neighborhood graph, and an out-of-sample extension is required for new data.
To map unseen snapshots onto the same latent space, the \texttt{transform} method of the trained Isomap model is used.
This method is based on the out-of-sample extension of Isomap proposed by \citet{NIPS2003}.
For a new snapshot ${\bm x} \in \mathbb{R}^P$, let ${\mathcal N}_{\bm X}^k({\bm x})$ be the set of its $k$ nearest neighbors in the training data.
The geodesic distance from ${\bm x}$ to the $i$-th training sample ${\bm x}_i$ is approximated as
\begin{equation}
	\label{eq:out_of_sample_distance}
	d_{\bm G}({\bm x},{\bm x}_i)
	=
	\min_{j \in {\mathcal N}_{\bm X}^k({\bm x})}
	\left[
	\left\|{\bm x}-{\bm x}_j\right\|_2 + d_{\bm G}({\bm x}_j,{\bm x}_i)
	\right],
\end{equation}
where $d_{\bm G}({\bm x}_j,{\bm x}_i)$ is the geodesic distance between the $j$-th and $i$-th training samples, obtained from the neighborhood graph constructed during training.
Next, the squared distances $d_{\bm G}({\bm x},{\bm x}_i)^2$ are centered using the statistics of the training distance matrix.
The centered inner-product vector ${\bm b}({\bm x}) \in \mathbb{R}^{N}$ is defined as
\begin{equation}
	\label{eq:out_of_sample_b}
	b_i({\bm x})
	=
	-\frac{1}{2}
	\left[
	d_{\bm G}({\bm x},{\bm x}_i)^2
	- \frac{1}{N}\sum_{j=1}^{N} d_{\bm G}({\bm x},{\bm x}_j)^2
	- \frac{1}{N}\sum_{j=1}^{N} d_{\bm G}({\bm x}_j,{\bm x}_i)^2
	+ \frac{1}{N^2} \sum_{j=1}^{N}\sum_{l=1}^{N} d_{\bm G}({\bm x}_j,{\bm x}_l)^2
	\right],
\end{equation}
and the $\ell$-th coordinate of the out-of-sample embedding is given by
\begin{equation}
	\gamma_\ell({\bm x})
	=
	\frac{1}{\sqrt{\lambda_\ell}} \sum_{i=1}^{N} b_i({\bm x})V_{i\ell},
	\qquad
	\ell=1,\dots,p,
\end{equation}
where $\lambda_\ell$ is the $\ell$-th eigenvalue obtained from the training data, and $V_{i\ell}$ is the $i$-th component of the corresponding eigenvector.
In this way, a new snapshot can be mapped onto the same $p$-dimensional latent space as in training, without reconstructing the neighborhood graph or recomputing the eigendecomposition.
Hereafter, this Isomap transformation is denoted by
\begin{equation}
	\label{eq:Isomap_transformation}
	{\bm r} = \mathcal{E}({\bm x}).
\end{equation}

In the present study, the control input $m(t)$ is taken into account in the dimensionality reduction of the training data.
Specifically, a term representing the difference in the input is added to Eq.~\eqref{eq:Euclidean}:
\begin{equation}
	\label{eq:Euclidean_with_control}
	d_{\bm X}({\bm x}_i,{\bm x}_j) = \sqrt{\bigl\|{\bm x}_i-{\bm x}_j\bigr\|^2_2 + \alpha^2(m_i-m_j)^2},
\end{equation}
where $\alpha$ is a scaling factor, set to $\alpha=200$.
Including the input in the data points makes the latent variables more likely to respond continuously to changes in the input.
This property is favorable for identifying the input-dependent dynamics $\dot{\bm r}={\bm f}(\bm r,m)$ in Sec.~\ref{sec:sindyc}.
The number of neighbors is set to $k=20$.

\subsection{Sparse identification of nonlinear dynamics with control}
\label{sec:sindyc}

Sparse identification of nonlinear dynamics (SINDy)~\citep{Brunton2016a} is a method for identifying dynamical models from data, and SINDYc~\citep{Brunton2016b} is an extension of SINDy to systems with control inputs.
In SINDy, the time evolution of the state variables is represented as a linear combination of candidate functions, and the coefficients are estimated by sparse regression.
The result is an interpretable model consisting of a few terms.
In SINDYc, the control input is also included in the candidate functions, and the identified model accounts for the effect of the input on the time evolution of the system.
Below, we describe the formulation of SINDy, its extension to SINDYc, the sparse regression procedure used in this study, and the identification conditions.

Consider a dynamical system for a $p$-dimensional state vector ${\bm r}(t)\in\mathbb{R}^p$,
\begin{equation}
	\label{eq:SINDy_system}
	\dot{\bm r}(t)={\bm f}({\bm r}(t)).
\end{equation}
Using $N$ samples at times $t_1,\dots,t_N$, the state data matrix ${\bm R}$ and its time-derivative matrix $\dot{\bm R}$ are defined as
\begin{align}
 {\bm R}
 &=
 \begin{bmatrix}
 {\bm r}(t_1)^{\mathsf T}\\
 \vdots\\
 {\bm r}(t_N)^{\mathsf T}
 \end{bmatrix}
 \in\mathbb{R}^{N\times p},
 &
 \dot{\bm R}
 &=
 \begin{bmatrix}
 \dot{\bm r}(t_1)^{\mathsf T}\\
 \vdots\\
 \dot{\bm r}(t_N)^{\mathsf T}
 \end{bmatrix}
 \in\mathbb{R}^{N\times p}.
\end{align}
Next, $n_\theta$ candidate functions $\{\theta_j\}_{j=1}^{n_\theta}$, such as constant, polynomial, and trigonometric terms, are prepared.
Each candidate function $\theta_j:\mathbb{R}^p\to\mathbb{R}$ is evaluated at all samples ${\bm r}(t_i)$ $(i=1,\dots,N)$, which gives the library matrix,
\begin{equation}
	\label{eq:library_matrix}
	{\bm\Theta}({\bm R})
	=
	\begin{bmatrix}
		\theta_1({\bm r}(t_1)) & \theta_2({\bm r}(t_1)) & \cdots & \theta_{n_\theta}({\bm r}(t_1))\\
		\theta_1({\bm r}(t_2)) & \theta_2({\bm r}(t_2)) & \cdots & \theta_{n_\theta}({\bm r}(t_2))\\
		\vdots & \vdots & \ddots & \vdots\\
		\theta_1({\bm r}(t_N)) & \theta_2({\bm r}(t_N)) & \cdots & \theta_{n_\theta}({\bm r}(t_N))
	\end{bmatrix}
	\in\mathbb{R}^{N\times n_\theta}.
\end{equation}
The state equation to be identified is then expressed as
\begin{equation}
	\label{eq:sindy_basic}
	\dot{\bm R}=\bm\Theta(\bm R)\bm\Xi,
\end{equation}
where ${\bm\Xi}\in\mathbb{R}^{n_\theta\times p}$ is the coefficient matrix.
The $\ell$-th column ${\bm\xi}_\ell$ of ${\bm\Xi}$ contains the coefficients of the candidate functions in the equation for $\dot{r}_\ell$.
Assuming that only a few terms govern the dynamics, SINDy estimates ${\bm\Xi}$ as a sparse matrix~\citep{Brunton2016a}.

For a system with a $q$-dimensional control input ${\bm m}(t)\in\mathbb{R}^q$, the state equation is written as
\begin{equation}
	\label{eq:SINDYc_system}
	\dot{\bm r}(t)={\bm f}({\bm r}(t),{\bm m}(t)).
\end{equation}
In SINDYc, the library is extended to functions of the state and the input~\citep{Brunton2016b}:
\begin{equation}
	\dot{\bm R}={\bm\Theta}({\bm R},{\bm M}){\bm\Xi},
	\label{eq:SINDYc_basic}
\end{equation}
where the input data matrix ${\bm M}$ is
\begin{equation}
	{\bm M}
	=
	\begin{bmatrix}
		{\bm m}(t_1)^{\mathsf T}\\
		\vdots\\
		{\bm m}(t_N)^{\mathsf T}
	\end{bmatrix}
	\in\mathbb{R}^{N\times q}.
\end{equation}
In addition to terms of the state alone, ${\bm\Theta}({\bm R},{\bm M})$ can include terms of the input and cross terms between the state and the input.
Hereafter, the number of columns of ${\bm\Theta}({\bm R},{\bm M})$ is again denoted by $n_\theta$.

In practice, Eq.~\eqref{eq:SINDYc_basic} does not hold exactly because of errors in numerical differentiation and measurement noise.
Hence, ${\bm\Xi}$ is identified by regression with a sparsity-promoting regularization.
In this study, adaptive Lasso~\citep{Zou2006} is used for the sparse regression, and the selection of the model structure (i.e., the terms) and the estimation of the coefficients are performed in two separate stages.

In the first stage, the following problem is solved for each component $\ell=1,\dots,p$ of the state:
\begin{equation}
 \hat{\bm\xi}_\ell
 =
 \arg\min_{{\bm\xi}_\ell}
 \left(
 \frac{1}{2N}
 \bigl\|\dot{\bm R}_\ell - {\bm\Theta}(\bm R, \bm M){\bm\xi}_\ell \bigr\|_2^2
 +
 \mu\sum_{j=1}^{n_\theta} w_j |\xi_{\ell,j}|
 \right),
 \label{eq:alasso}
\end{equation}
where $\dot{\bm R}_\ell$ is the $\ell$-th column of $\dot{\bm R}$, $\mu>0$ is the regularization parameter, and $w_j$ is the weight for each term.
The weights are initialized to $w_j=1$ and updated as $w_j=1/|\hat{\xi}_{\ell,j}|$ using the previous estimate, and Eq.~\eqref{eq:alasso} is solved repeatedly until the weights converge.
Terms with small coefficients receive large weights and are penalized strongly.
As a result, the coefficients of unnecessary terms are driven to zero, whereas dominant terms are shrunk less than in the standard Lasso~\citep{Zou2006}.
Because the input term is essential for designing the control law with NMPC, this term is excluded from the regularization.
After adaptive Lasso is applied to the state terms, the coefficient of the input term is obtained from the residual by ordinary least squares (OLS).
This stage gives the set of terms with nonzero coefficients, $\mathcal{S}_\ell=\{\,j \mid \hat{\xi}_{\ell,j}\neq 0\,\}$.

However, the $L_1$ regularization also shrinks the coefficients of the selected terms toward zero, which leads to systematic underestimation of the coefficients.
In particular, if the coefficients of the linear terms representing the rotation associated with the vortex shedding are shrunk, the natural frequency of the model is underestimated, and phase errors accumulate over the prediction horizon of NMPC.
To remove this bias, the coefficients are re-estimated in the second stage by OLS without regularization, using the library $\bm\Theta_{\mathcal{S}_\ell}$ consisting only of the terms selected in the first stage:
\begin{equation}
	\hat{\bm\xi}_{\ell,\mathcal{S}_\ell}
	=
	\arg\min_{\bm\xi}\bigl\|\dot{\bm R}_\ell-\bm\Theta_{\mathcal{S}_\ell}\bm\xi\bigr\|_2^2
	=
	\bigl(\bm\Theta_{\mathcal{S}_\ell}^{\mathsf T}\bm\Theta_{\mathcal{S}_\ell}\bigr)^{-1}
	\bm\Theta_{\mathcal{S}_\ell}^{\mathsf T}\dot{\bm R}_\ell.
	\label{eq:ols_refit}
\end{equation}
The coefficients of the unselected terms are set to zero.
Using adaptive Lasso only for selecting the structure and OLS for estimating the coefficients removes the shrinkage bias due to the $L_1$ regularization while keeping the model sparse~\citep{Belloni2013}.

In this study, SINDYc is applied with the two-dimensional latent variables ${\bm r}=(r_1,\,r_2)^{\mathsf T}\in\mathbb{R}^2$ obtained by Isomap as the state ($p=2$) and the blowing/suction intensity $m\in\mathbb{R}$ as the input ($q=1$).
Both the latent variables ($r_1$ and $r_2$) and the input $m$ are standardized with the mean and standard deviation of the training data before the regression.
The time derivative $\dot{\bm r}$ is computed by the second-order central difference,
\begin{equation}
	\dot{\bm r}(t_i) \simeq \frac{{\bm r}(t_{i+1})-{\bm r}(t_{i-1})}{2\Delta t_{\rm data}},
\end{equation}
and $N=3998$ samples, excluding the two end points, are used for the regression.
The library consists of $n_\theta=11$ candidate functions, which are the polynomials of the latent variables up to third order and the linear term of the input:
\begin{equation}
	\{\theta_j\}_{j=1}^{11}
	=
	\{1,\ r_1,\ r_2,\ r_1^2,\ r_1r_2,\ r_2^2,\ r_1^3,\ r_1^2r_2,\ r_1r_2^2,\ r_2^3,\ m\}.
	\label{eq:library_cubic}
\end{equation}
The polynomials are taken up to third order to include the nonlinear terms that represent the amplitude saturation of the vortex shedding.
As described in Sec.~\ref{sec:nonlinear_method}, the vortex shedding in the cylinder wake is described by the Stuart--Landau equation.
In this equation, the amplitude saturation and the amplitude-dependent frequency are represented by the lowest-order nonlinear term $|z|^2z$ for $z=r_1+ir_2$.
In real form, this term consists of the cubic terms $r_1^3$, $r_1^2r_2$, $r_1r_2^2$, and $r_2^3$.
Third order is the lowest degree that contains the nonlinear term of the Stuart--Landau equation.
The effect of the polynomial degree on the identified model is examined in Appendix~\ref{app:degree}.
The regularization parameter $\mu$ is varied from $10^{-9}$ to $10^{3}$, and the selected terms are examined.
The weights of adaptive Lasso are updated up to $200$ times, and the update is stopped when the mean square change in the weights falls below $10^{-8}$.

\subsection{Nonlinear model predictive control}
\label{sec:nmpc}
\begin{figure}[t]
	\centering
	\includegraphics[width=\textwidth]{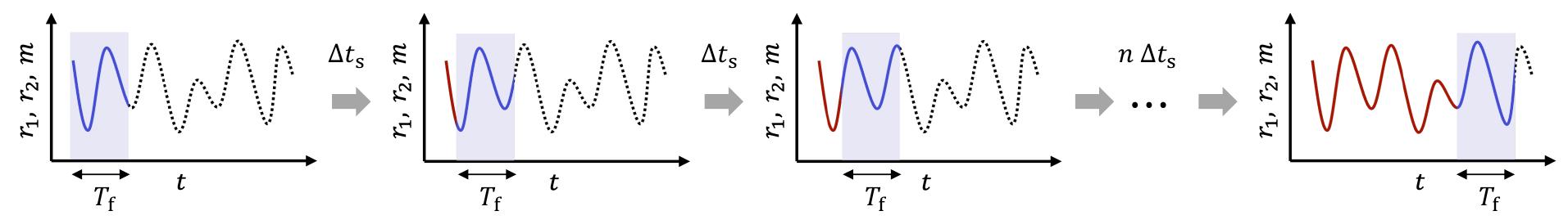}
	\caption{Schematic of NMPC.}
	\label{fig:NMPC}
\end{figure}

In the present study, the control input is determined using the latent dynamics identified by SINDYc as the prediction model.
In NMPC~\citep{Katayama2020}, a nonlinear model can be used as the prediction model.
As shown in Fig.~\ref{fig:NMPC}, NMPC solves, at each sampling time, an optimal control problem over a finite prediction horizon, starting from the state observed at that time.
Only the first input of the obtained optimal input sequence is applied to the system.
At the next sampling time, the optimal control problem is solved again from the newly observed state.
The repeated observation and optimization enable NMPC to operate as a feedback controller, which successively compensates for model errors and disturbances.

The standardized latent variables ${\bm r}(t)\in\mathbb{R}^2$ obtained by Isomap are used as the state, and the blowing/suction intensity $m(t)\in\mathbb{R}$ is used as the input.
The prediction model is the system identified by SINDYc, Eq.~\eqref{eq:SINDYc_system}, i.e.,
\begin{equation}
	\dot{\bm r}(t)={\bm f}({\bm r}(t),m(t)).
	\label{eq:nmpc_model}
\end{equation}
At time $t$, the optimal control problem minimizes the cost function
\begin{equation}
	J = \Phi({\bm r}(t+T_{\rm f})) + \int_{t}^{t+T_{\rm f}} L({\bm r}(\tau),m(\tau))\,d\tau
	\label{eq:nmpc_cost}
\end{equation}
for the predicted state ${\bm r}(\tau)$ and input $m(\tau)$ over the prediction horizon $[t,t+T_{\rm f}]$, subject to Eq.~\eqref{eq:nmpc_model} and the input constraint
\begin{equation}
	|m(\tau)|\le m_{\max}.
	\label{eq:input_constraint}
\end{equation}
The terminal cost $\Phi$ and the stage cost $L$ are quadratic forms that penalize the deviation from the reference state ${\bm r}_{\rm ref}$ and the magnitude of the input:
\begin{align}
	\Phi({\bm r})
	&=\frac{1}{2}({\bm r}-{\bm r}_{\rm ref})^{\mathsf T}{\bm P}_f({\bm r}-{\bm r}_{\rm ref}),
	\label{eq:terminal_cost}\\
	L({\bm r},m)
	&=\frac{1}{2}({\bm r}-{\bm r}_{\rm ref})^{\mathsf T}{\bm Q}({\bm r}-{\bm r}_{\rm ref})+\frac{1}{2}R\,m^2,
	\label{eq:stage_cost}
\end{align}
where ${\bm P}_f$ is the terminal weight matrix, ${\bm Q}$ is the state weight matrix, and $R>0$ is the input weight.
We set the prediction horizon to $T_{\rm f}=6$, which corresponds to approximately one vortex shedding period, and the state weight to ${\bm Q}={\bm I}_2$.
The control performance is examined for $25\le R \le 400$.
As shown in Sec.~\ref{sec:isomap_result}, the drag coefficient $C_D$ decreases as the latent variables approach the origin.
The reference state is therefore set to ${\bm r}_{\rm ref}={\bm 0}$, and NMPC seeks inputs that drive the latent variables toward the origin.

For the terminal weight ${\bm P}_f$, we use the stabilizing solution ${\bm P}_\infty$ of the continuous-time algebraic Riccati equation,
\begin{equation}
	{\bm A}^{\mathsf T}{\bm P}_\infty+{\bm P}_\infty{\bm A}
	-{\bm P}_\infty{\bm B}R^{-1}{\bm B}^{\mathsf T}{\bm P}_\infty+{\bm Q}={\bm O},
	\label{eq:care}
\end{equation}
where ${\bm A}=\partial{\bm f}/\partial{\bm r}$ and ${\bm B}=\partial{\bm f}/\partial m$ are the matrices of the model linearized about the origin.
For the linear model identified in Sec.~\ref{sec:sindyc_result}, these matrices coincide with ${\bm A}$ and ${\bm B}$ in Eq.~\eqref{eq:linear_model}.
With ${\bm P}_f={\bm P}_\infty$, the terminal cost approximates the cost over the infinite horizon beyond the prediction horizon (quasi-infinite horizon MPC~\citep{Chen1998}).
For a linear model with inactive constraints, NMPC then acts as linear state feedback with a constant gain, as in LQR, even with a finite $T_{\rm f}$.
We use ${\bm P}_f={\bm P}_\infty$ because, with a small terminal weight such as ${\bm P}_f={\bm I}_2$, the effect of the input is hardly reflected in the cost over a prediction horizon of $T_{\rm f}\approx6$, and appropriate inputs are not obtained.

The input constraint~\eqref{eq:input_constraint} is replaced by the equality constraint
\begin{equation}
	m^2+m_{\rm d}^2-m_{\max}^2=0
\end{equation}
with a dummy input $m_{\rm d}$, and the term $-w_{\rm d}m_{\rm d}$ ($w_{\rm d}>0$) is added to the stage cost~\citep{Ohtsuka2004}.
We set $m_{\max}=1$, which corresponds to the uniform inflow velocity $U_\infty$, and $w_{\rm d}=0.1$.

The necessary conditions for optimality of this problem are given as a two-point boundary-value problem including the costate.
In this study, the prediction horizon is divided into $N_{\rm f}$ intervals, and the discretized problem is solved by the continuation/generalized minimum residual (C/GMRES) method~\citep{Ohtsuka2004}, which is suitable for real-time computation.
Let ${\bm U}(t)$ be the vector of unknowns, consisting of the input, the dummy input, the Lagrange multiplier, and the state and costate at each grid point, and let ${\bm F}({\bm U}(t),{\bm r}(t),t)={\bm 0}$ denote the discretized optimality conditions.
Instead of solving ${\bm F}={\bm 0}$ iteratively at every sampling time, the C/GMRES method computes the rate of change $\dot{\bm U}$ such that
\begin{equation}
	\dot{\bm F}=-\zeta{\bm F}
\end{equation}
is satisfied, where $\zeta>0$ is a stabilization parameter, and the solution is traced in time (continuation method).
The linear equation for $\dot{\bm U}$ is solved by GMRES, in which the products of the Jacobian and vectors are approximated by forward differences.
We use the multiple-shooting formulation, in which the state and costate at each grid point are also included in the unknowns.
At the initial time, the solution of the problem with zero horizon length, converged by the Newton--GMRES method, is used as the initial guess.

We implement NMPC with AutoGenU for Jupyter~\citep{Katayama2020}.
This open-source tool derives the optimality conditions symbolically from the model ${\bm f}$, the cost functions $L$ and $\Phi$, and the constraints written in Python (SymPy), and generates C++ code for the C/GMRES solver.
The generated solver is built as a Python module and called at each sampling time from the Python program that runs the DNS; in this way, the DNS and NMPC are coupled.
Table~\ref{tab:nmpc_params} lists the NMPC parameters.

\begin{table}[t]
	\centering
	\caption{Parameters of NMPC for the linear and nonlinear models.}
	\label{tab:nmpc_params}
	\begin{tabular}{llll}
		\toprule
		& & Linear model & Nonlinear model \\
		\midrule
		Prediction horizon & $T_{\rm f}$ & $6.0$ & $6.0$ \\
		Number of horizon grids & $N_{\rm f}$ & $100$ & $400$ \\
		Sampling period & $\Delta t_{\rm s}$ & $5.0\times10^{-3}$ & $5.0\times10^{-3}$ \\
		Stabilization parameter & $\zeta$ & $200$ & $200$ \\
		Max.\ GMRES iterations & $k_{\max}$ & $5$ & $10$ \\
		Finite-difference step & $\varepsilon$ & $1.0\times10^{-8}$ & $1.0\times10^{-8}$ \\
		State weight & ${\bm Q}$ & ${\rm diag}(1,1)$ & ${\rm diag}(1,1)$ \\
		Input weight & $R$ & $25$--$400$ (selected: $210$) & $7$--$13$ (selected: $7.5$) \\
		Terminal weight & ${\bm P}_f$ & ${\bm P}_\infty$ (Eq.~\eqref{eq:care}) & ${\bm I}_2$ \\
		Reference state & ${\bm r}_{\rm ref}$ & ${\bm 0}$ & ${\bm 0}$ \\
		Input bound & $m_{\max}$ & $1.0$ & $0.5$ \\
		Dummy-input weight & $w_{\rm d}$ & $0.1$ & $10^{-3}$ \\
		\bottomrule
	\end{tabular}
\end{table}

\subsection{Feedback control}
\label{sec:feedback}
\begin{figure}[t]
	\centering
	\includegraphics[width=0.9\textwidth]{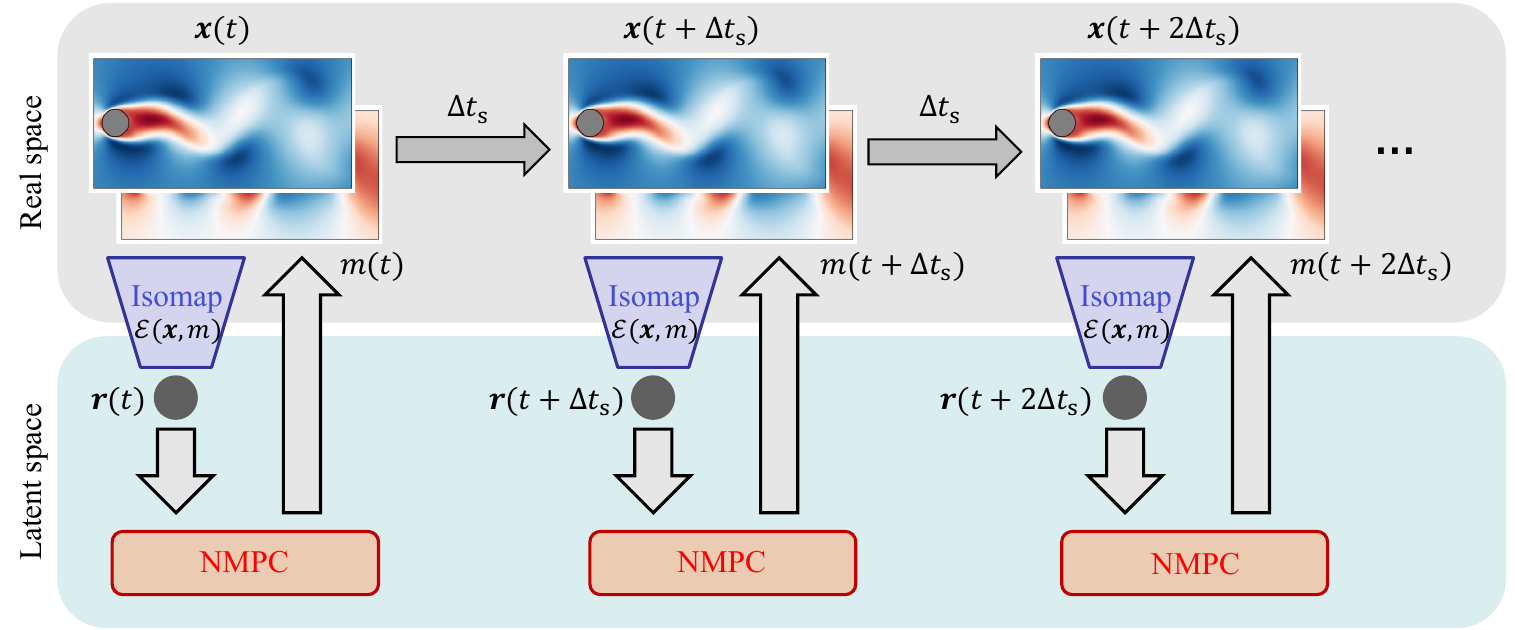}
	\caption{Schematic of the feedback control using Isomap and NMPC. At every sampling period $\Delta t_{\rm s}$, the velocity field ${\bm x}$ is mapped onto the latent variables ${\bm r}$ by the Isomap transformation $\mathcal{E}$, and NMPC computes the control input $m$ applied to the DNS.}
	\label{fig:Feedback}
\end{figure}

As shown in Fig.~\ref{fig:Feedback}, the feedback control couples the flow field computed by DNS in the real space with NMPC operating in the latent space obtained by Isomap.
The control input is updated every sampling period $\Delta t_{\rm s}=n_{\rm s}\Delta t_{\rm DNS}$.
Because the prediction model~\eqref{eq:nmpc_model} is identified as a continuous-time system, the state can be observed and the input updated at intervals shorter than the sampling interval $\Delta t_{\rm data}$ of the training data.
We set $n_{\rm s}=2$, which gives $\Delta t_{\rm s}=\Delta t_{\rm data}/50=5.0\times10^{-3}$.
This sampling period is approximately $1/1200$ of the vortex shedding period $T\approx6$, and the NMPC solution can follow the change in the flow field continuously.
The control starts at $t=0$ from the uncontrolled periodic flow, and the DNS is performed until $t=250$.

The procedure at each sampling time $t$ is as follows.
First, the velocity field vector ${\bm x}(t)\in\mathbb{R}^P$, in the same format as the training data, is obtained from the DNS velocity field at time $t$.
Second, ${\bm x}(t)$ is mapped onto the latent space by the out-of-sample extension of the trained Isomap.
Following Eq.~\eqref{eq:Euclidean_with_control}, the distances are computed with the vector $[{\bm x}(t)^{\mathsf T},\,\alpha\,m(t-\Delta t_{\rm s})]^{\mathsf T}$, in which the control input is appended to the velocity field vector.
The previous input $m(t-\Delta t_{\rm s})$, which was applied until time $t$, is used here because the new input $m(t)$ has not yet been determined at time $t$.
The resulting coordinates are standardized with the mean and standard deviation of the training data, which gives the state ${\bm r}(t)=\mathcal{E}\bigl({\bm x}(t),m(t-\Delta t_{\rm s})\bigr)$.
Third, the optimal control problem with ${\bm r}(t)$ as the initial state is solved by the C/GMRES method, which gives the optimal input sequence $m^*(\tau;t)$ over the prediction horizon $[t,t+T_{\rm f}]$.
The solution at the previous sampling time is used as the initial guess and updated by the continuation method.
Fourth, only the first input of the optimal sequence is adopted, i.e., $m(t)=m^*(t;t)$.
This input is held constant over $[t,t+\Delta t_{\rm s})$, and Eqs.~\eqref{eq:NS1} and \eqref{eq:NS2} are advanced by $\Delta t_{\rm s}$.
These steps are repeated with $t\leftarrow t+\Delta t_{\rm s}$.

\subsection{Extension to a nonlinear model}
\label{sec:nonlinear_method}
As shown in Sec.~\ref{sec:sindyc_result}, the model identified by SINDYc from the multisine data is linear and does not represent the growth or saturation of the vortex shedding amplitude.
This is presumably because the multisine data are mainly distributed near the limit cycle of the uncontrolled flow (Fig.~\ref{fig:latentspace_Isomap}), and the dynamics in the amplitude direction are not sufficiently excited.
To overcome this limitation, the proposed framework is extended to a nonlinear model by enlarging the training data and by fixing the model structure to the Stuart--Landau equation.

Isomap is trained with three kinds of data.
The first is the multisine data described in Sec.~\ref{sec:dns}.
The second is data of flows under linear state feedback, $m={\bm h}^{\mathsf T}{\bm r}$.
The magnitude of the gain vector is fixed to $|{\bm h}|=0.1$, and its direction $\angle{\bm h}$, which determines the phase of the input relative to the vortex shedding, is varied over $12$ values within one cycle ($0^\circ\le\angle{\bm h}<360^\circ$).
The third is data from the parameter study of NMPC with the linear model on the input weight $R$ (Sec.~\ref{sec:control}) for $R=25$, $50$, and $100$--$390$ at intervals of $10$.
The nonlinear model is identified from the same data as Isomap, in addition to data of uncontrolled transient flows described below.

Transient flows, in which the vortex shedding grows from the steady flow and saturates to the limit cycle, are important for identifying the dynamics in the amplitude direction.
In a transient flow, however, the amplitude and the mean flow change in time together with the phase of the vortex shedding.
Consequently, unlike in a periodic flow, shifting a single time series in time does not give flow fields that are at the same growth stage but differ only in phase.
Following \citet{Nakamura2025}, we use DNS to obtain several transient flows that differ only in their initial phase.
First, the symmetric steady solution ${\bm u}_{\rm s}$ is obtained by time integration with the top--bottom symmetry imposed.
Next, DNS is performed with a small perturbation added to ${\bm u}_{\rm s}$, and the unstable mode ${\bm\psi}$ is identified by applying DMD~\citep{DMD} to the velocity fields in the linear growth regime of the perturbation.
With this unstable mode, the initial condition is given by
\begin{equation}
	{\bm u}(t=0;\beta)={\bm u}_{\rm s}+2\eta\,{\rm Re}\left[e^{i\beta}{\bm\psi}\right],
	\label{eq:transient_ic}
\end{equation}
where ${\bm\psi}$ is normalized to have a unit $L^2$ norm over the computational domain, i.e., $\|{\bm\psi}\|_{L^2}=1$, $\eta=0.001\|{\bm u}_{\rm s}\|_{L^2}$ is the amplitude of the perturbation, and $\beta$ is the initial phase with respect to the mode.
Because the perturbation amplitude is common and only the initial phase $\beta$ is varied in Eq.~\eqref{eq:transient_ic}, the resulting flow fields at the same time instant are at the same growth stage and differ only in phase.
For four cases, $\beta=0^\circ$, $90^\circ$, $180^\circ$, and $270^\circ$, DNS is performed until $t=100$, and the velocity fields in $1\le t\le100$ are used for identifying the nonlinear model.

The model has the form of the Stuart--Landau equation~\citep{Provansal1987,PODnoack} with additional terms for the control input $m$,
\begin{equation}
	\dot z=(\sigma_l+i\omega_l)z-(\kappa_r-i\kappa_i)|z|^2z+(b_1+ib_2)m+(c_{11}r_1+c_{12}r_2)m+i(c_{21}r_1+c_{22}r_2)m,
	\label{eq:SL}
\end{equation}
and its coefficients are identified by least squares.
Here, $z=r_1+ir_2$, $\sigma_l$ is the linear growth rate, $\omega_l$ is the angular frequency, $\kappa_r$ represents the amplitude saturation, and $\kappa_i$ represents the amplitude-dependent change in frequency.
In the cylinder wake, the steady flow becomes unstable when the Reynolds number exceeds a critical value (${\rm Re}_D\simeq46$--$47$), and periodic vortex shedding arises through a supercritical Hopf bifurcation~\citep{Provansal1987,Dusek1994,Barkley2006}.
The vortex shedding amplitude then grows exponentially from the steady flow and saturates to a constant value, and this evolution is well described by the Landau equation~\citep{Provansal1987,Dusek1994}.
The frequency has also been reported to increase with the amplitude~\citep{Dusek1994,Barkley2006}.
Although ${\rm Re}_D=100$ is far from the critical value, \citet{PODnoack} showed that a similar amplitude equation is obtained at ${\rm Re}_D=100$.
They constructed a mean-field model with three degrees of freedom, consisting of two modes representing the vortex shedding and a shift mode representing the deformation of the mean flow.
They further showed that the amplitude of the shift mode, which arises from the quadratic nonlinearity of the Navier--Stokes equations, is slaved to the vortex shedding amplitude, and that eliminating the shift mode yields a system with two degrees of freedom that contains the cubic term $|z|^2z$.
The input-free terms of Eq.~\eqref{eq:SL} are included in the polynomial library up to third order in Sec.~\ref{sec:sindyc}.
In this section, however, the model structure is fixed to Eq.~\eqref{eq:SL}, and SINDYc is not used to select the terms.

The settings of NMPC with the nonlinear model differ from those with the linear model in the following respects.
First, the input term is not included in the Isomap distance, i.e., Eq.~\eqref{eq:Euclidean} is used.
Second, the origin of the latent space is set to the Isomap embedding of the symmetric steady solution, and the latent variables are normalized by a single root-mean-square (RMS) value shared by $r_1$ and $r_2$, instead of being standardized separately.
Third, the input weight is examined in the range $7\le R\le13$, and the terminal weight is fixed to ${\bm P}_f={\bm I}_2$ instead of the Riccati solution.
Because the origin of the Stuart--Landau model is unstable ($\sigma_l>0$), the Riccati solution for the model linearized about the origin gives a feedback gain that does not approach zero even for a large $R$.
In preliminary tests, the terminal weight ${\bm P}_f={\bm P}_\infty$ caused the input to reach the constraint.
Fourth, the number of horizon grids is increased to $N_{\rm f}=400$.
The C/GMRES method discretizes the prediction by the forward Euler scheme.
This scheme amplifies the rotation of $z$ with angular frequency $\omega_l+\kappa_i|z|^2$ and adds a spurious growth rate of approximately $(\omega_l+\kappa_i|z|^2)^2\Delta\tau/2$, where $\Delta\tau=T_{\rm f}/N_{\rm f}$ is the grid interval.
For $N_{\rm f}=100$, this spurious growth rate is $0.023$--$0.034$ for the identified model, which is comparable to the linear growth rate $\sigma_l=0.0397$; $N_{\rm f}=400$ reduces the rate to $0.006$--$0.009$.
Accordingly, the maximum number of GMRES iterations is increased to $k_{\max}=10$.
Fifth, the input bound is set to $m_{\max}=0.5$, which approximately corresponds to the maximum input of the multisine data, and the dummy-input weight is reduced to $w_{\rm d}=10^{-3}$.
The dummy-input term adds an effective input weight of approximately $w_{\rm d}/m_{\max}$ to $R$; the smaller $w_{\rm d}$ keeps this term negligible compared with the smaller $R$ used for the nonlinear model.
The other parameters are listed in Table~\ref{tab:nmpc_params}.

\section{Results and discussion}
\label{sec:results}

\subsection{Dimensionality reduction by Isomap}
\label{sec:isomap_result}
\begin{figure}[!tb]
	\centering
	\includegraphics[width=0.55\textwidth]{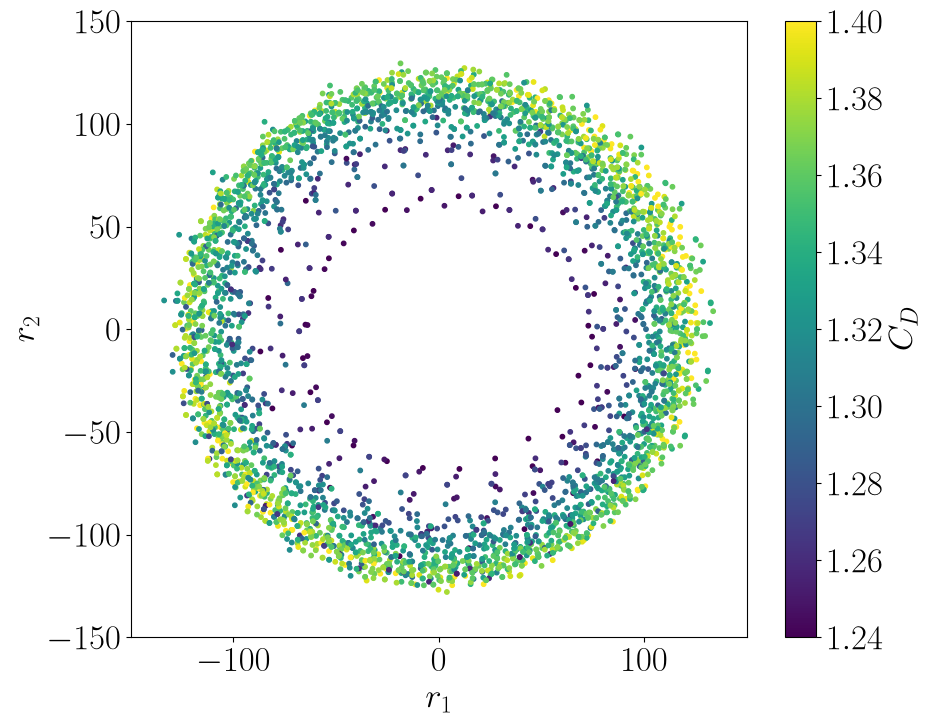}
	\caption{Latent variables of the training data obtained by Isomap, colored by the drag coefficient $C_D$. The latent variables are shown before standardization.}
	\label{fig:latentspace_Isomap}
\end{figure}
Figure~\ref{fig:latentspace_Isomap} shows the distribution of the two-dimensional latent variables obtained by applying Isomap to the training data with the multisine input.
The color indicates the drag coefficient $C_D$ of each snapshot.
The periodic vortex shedding behind the cylinder is represented as a nearly circular closed trajectory in the latent space.
This suggests that the phase of the vortex shedding corresponds to the angle on the orbit, and the strength of the vortex shedding to the distance from the origin.
The color distribution also shows that states with lower drag tend to lie closer to the origin.
Driving the latent variables toward the origin is expected to reduce the drag.
For this reason, the reference state of NMPC is set to ${\bm r}_{\rm ref}=(0,\,0)^{\mathsf T}$, as described in Sec.~\ref{sec:nmpc}.

\subsection{Identification of the latent dynamics by SINDYc}
\label{sec:sindyc_result}
\begin{figure}[!tb]
	\centering
	\includegraphics[width=0.6\textwidth]{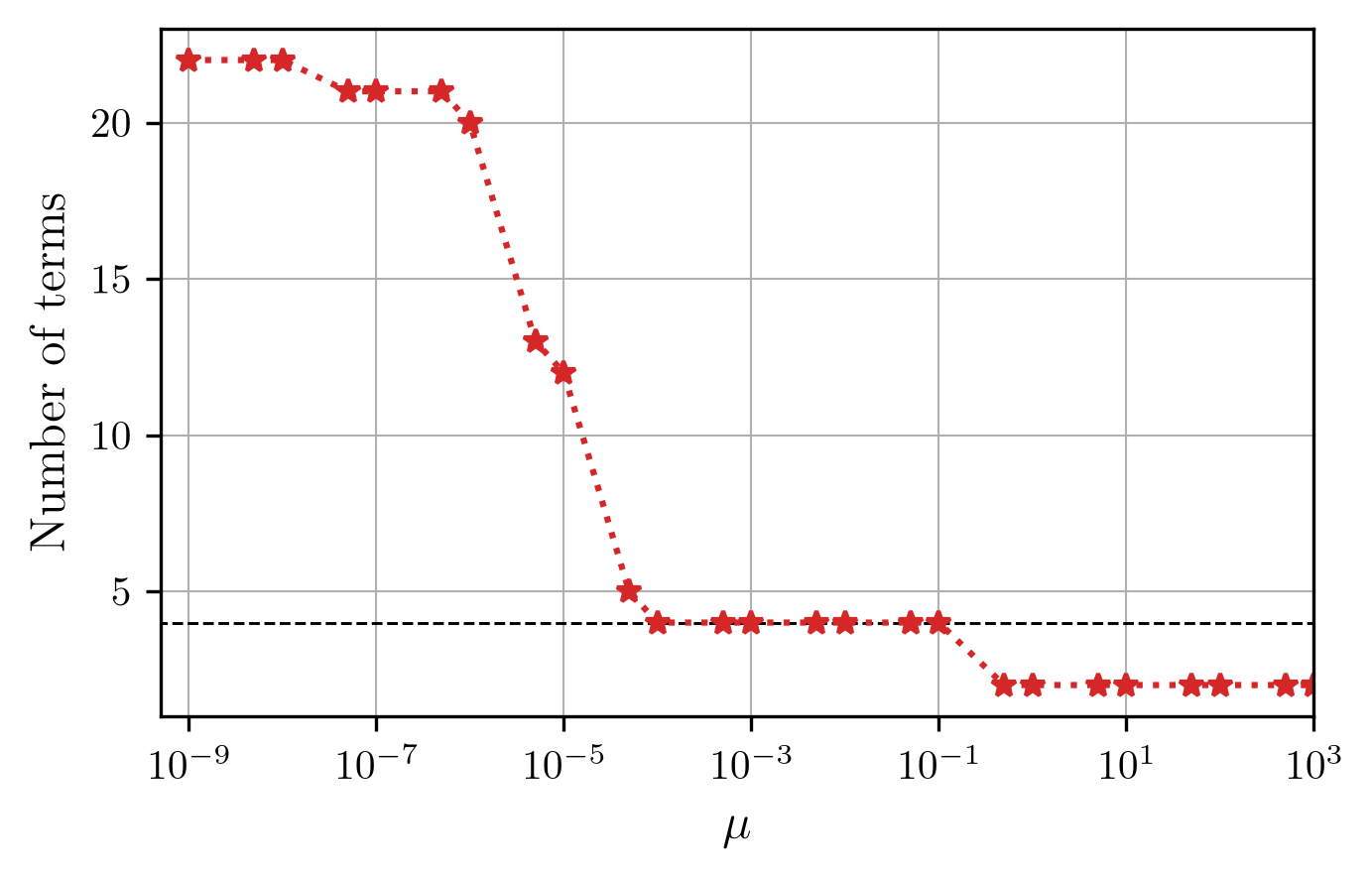}
	\caption{Number of terms selected by adaptive Lasso against the regularization parameter $\mu$. The dashed line indicates four terms.}
	\label{fig:alasso_terms}
\end{figure}
Figure~\ref{fig:alasso_terms} shows the total number of terms selected by adaptive Lasso against the regularization parameter $\mu$.
Because the input term $m$ is excluded from the regularization, this term is always included in each equation.
For small $\mu$, almost all candidate functions are selected.
As $\mu$ increases, the number of terms decreases and remains four over a wide range, $10^{-4}\le\mu\le10^{-1}$.
For larger $\mu$, all state terms are removed, and only the two control input terms remain.
The same four terms are also selected when the polynomial degree is varied from two to five (Appendix~\ref{app:degree}).
These results indicate that, for $10^{-4}\le\mu\le10^{-1}$, the same terms are retained regardless of $\mu$ and the polynomial degree, and that the model structure is robust within this range.
We adopt $\mu=10^{-1}$ and re-estimate the coefficients of the selected terms by Eq.~\eqref{eq:ols_refit}, which gives
\begin{equation}
	\begin{aligned}
		\frac{dr_1}{dt}&=-1.043\,r_2-0.01782\,m, \\
		\frac{dr_2}{dt}&=1.046\,r_1+0.03336\,m.
	\end{aligned}
	\label{eq:SINDy_Isomap}
\end{equation}
Although the candidates include the cubic terms corresponding to the nonlinear term of the Stuart--Landau equation, the model selected by sparse regression is linear.
Equation~\eqref{eq:SINDy_Isomap} can be written with a matrix ${\bm A}\in\mathbb{R}^{2\times2}$ and a vector ${\bm B}\in\mathbb{R}^{2}$ as
\begin{equation}
	\dot{\bm r}={\bm A}{\bm r}+{\bm B}m,
	\qquad
	{\bm A}=
	\begin{bmatrix}
		0 & -1.043\\
		1.046 & 0
	\end{bmatrix},
	\qquad
	{\bm B}=
	\begin{bmatrix}
		-0.01782\\
		0.03336
	\end{bmatrix}.
	\label{eq:linear_model}
\end{equation}
The diagonal elements of ${\bm A}$ are zero, and the two off-diagonal elements have opposite signs and nearly equal magnitudes, which differ by only approximately $0.3\%$.
With the mean magnitude of the off-diagonal elements, $\Omega=1.045$, the matrix is approximated as
\begin{equation}
	{\bm A}\simeq
	\begin{bmatrix}
		0 & -\Omega\\
		\Omega & 0
	\end{bmatrix}.
\end{equation}
The eigenvalues of ${\bm A}$ are then purely imaginary, $\pm i\Omega$, and the solution of Eq.~\eqref{eq:linear_model} without input ($m=0$) is
\begin{equation}
	{\bm r}(t)\simeq a
	\begin{bmatrix}
		\cos(\Omega t+\delta)\\
		\sin(\Omega t+\delta)
	\end{bmatrix},
\end{equation}
where $a$ and $\delta$ are constants.
This solution represents a counterclockwise rotation at the angular frequency $\Omega$ at a constant distance $a$ from the origin.
The rotation frequency $\Omega/2\pi\simeq0.166$ agrees reasonably well with the Strouhal number of the uncontrolled flow, ${\rm St}=0.171$.
This result indicates that ${\bm A}$ represents the periodic motion of the vortex shedding.
The vector ${\bm B}$ represents the direction and magnitude by which the input $m$ changes the latent variables, and NMPC computes, through ${\bm B}$, the optimal input that brings the latent variables toward the origin.
The zero real part of the eigenvalues of ${\bm A}$ means that the model contains no growth or decay of the amplitude.
In other words, the model allows circular orbits of any radius equally, and has no mechanism that determines the limit-cycle amplitude of the uncontrolled flow.
The results of the extension to a nonlinear model based on this observation are presented in Sec.~\ref{sec:nonlinear}.

\subsection{Feedback control by NMPC}
\label{sec:control}
\begin{figure}[b]
	\centering
	\includegraphics[width=\textwidth]{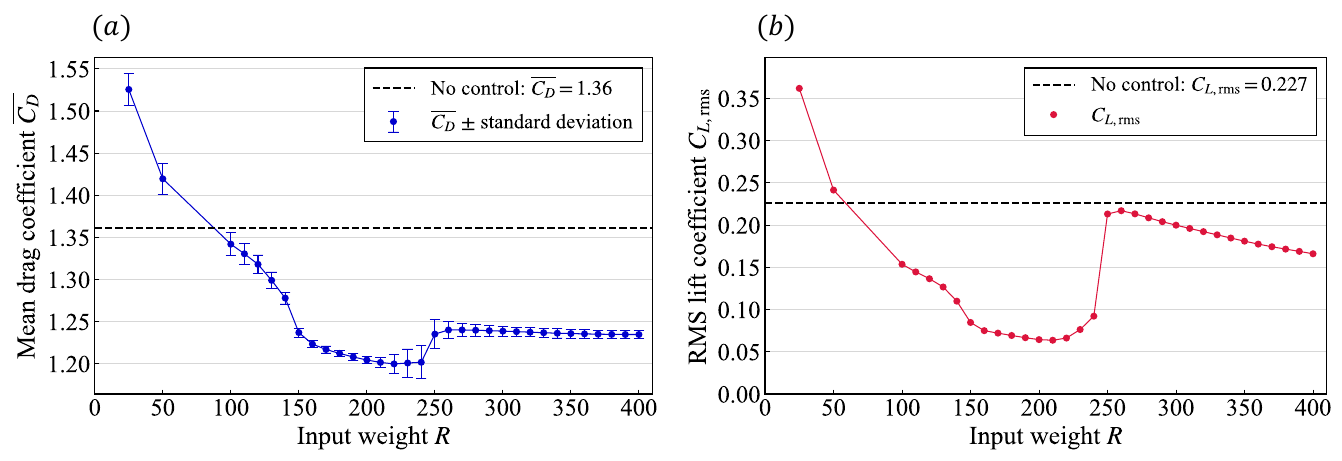}
	\caption{($a$) Mean drag coefficient $\overline{C}_D$ and ($b$) RMS value of the lift coefficient $C_{L,{\rm rms}}$ against the input weight $R$. The error bars in ($a$) indicate the standard deviation of $C_D$.}
	\label{fig:CD_vs_r}
\end{figure}
This section presents the results of the feedback control by NMPC with Eq.~\eqref{eq:linear_model} as the prediction model.
Figure~\ref{fig:CD_vs_r} shows ($a$) the mean drag coefficient $\overline{C}_D$ and ($b$) the RMS value of the lift coefficient against the input weight $R$ for $25\le R\le400$.
Throughout this paper, statistics are time-averaged over $100\le t<250$.
As shown in Fig.~\ref{fig:CD_vs_r}($a$), for small $R$ ($R\le140$), i.e., large inputs, the drag is not sufficiently reduced, and for $R\le50$ the mean drag even exceeds that of the uncontrolled flow.
Two reasons are considered: extrapolation of the identified model, and excitation of the vortex shedding by excessive inputs.
For $R=25$, the input reaches $|m|=0.70$, and inputs outside the training range are applied during approximately $50\%$ of the evaluation interval; the prediction accuracy of the identified model is therefore not guaranteed.
For $R=50$, $|m|$ reaches $0.50$, which is the upper end of the training range, where the training data are sparse ($|m|>0.4$ in only approximately $1\%$ of the multisine data).
Moreover, $|m|=0.50$ corresponds to blowing and suction at approximately half the uniform inflow velocity, which can no longer be regarded as a small perturbation to the flow.
In fact, for $R\le50$, the RMS value of the lift coefficient exceeds that of the uncontrolled flow (Fig.~\ref{fig:CD_vs_r}($b$)).
This suggests that strong blowing and suction itself imposes a strong periodic disturbance on the wake, and excites and amplifies the vortex shedding instead of suppressing it.
As shown in Fig.~\ref{fig:CD_vs_r}($b$), for large $R$ ($R\ge250$), i.e., small inputs, the RMS value of the lift coefficient is $0.17$--$0.22$, approximately $2.6$--$3.4$ times that for $R=210$.
For $R=210$, the RMS value of the lift coefficient is the smallest, and the mean drag is also almost the smallest; the difference from the minimum obtained at $R=220$ is $0.1\%$.
The results for $R=210$ are therefore presented below as the best case.

\begin{figure}[t]
	\centering
	\includegraphics[width=0.65\textwidth]{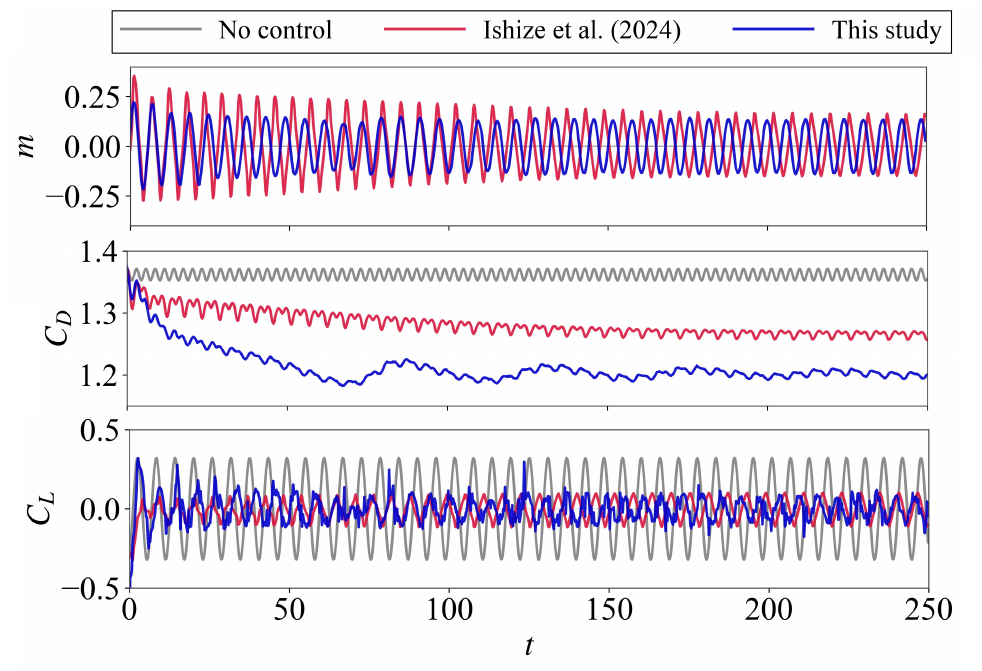}
	\caption{Time variation of the control input $m$, the drag coefficient $C_D$, and the lift coefficient $C_L$ ($R=210$).}
	\label{fig:timevariation_mCDCL}
\end{figure}

Figure~\ref{fig:timevariation_mCDCL} shows the time variation of the control input $m$, the drag coefficient $C_D$, and the lift coefficient $C_L$ for $R=210$.
The gray, red, and blue lines indicate the uncontrolled flow, the previous study by \citet{Ishize2024}, and the present study, respectively.
The control input of the present study oscillates at nearly the same period as the vortex shedding, and its amplitude decreases gradually.
The RMS value of the input over $100\le t<250$ is $0.098$, which is slightly smaller than that of \citeauthor{Ishize2024}, $0.105$.
The drag coefficient decreases with oscillation from the start of control, reaches its minimum, $C_{D,\min}=1.182$, at $t_{\min}\simeq67$, then increases slightly, and becomes quasi-steady around $C_D\simeq1.20$.
The time-averaged drag coefficient over $100\le t<250$ is $\overline{C}_D=1.202$ for the present study and $1.270$ for \citeauthor{Ishize2024}
Relative to the uncontrolled value, $\overline{C}_D=1.36$, the drag is reduced by $11.7\%$ in the present study and by $6.6\%$ in the study of \citeauthor{Ishize2024}
With the control of \citeauthor{Ishize2024}, the drag coefficient decreases slowly until $t\simeq250$ and remains almost constant afterward.
Even when averaged over $250\le t<1250$, their drag reduction is $7.0\%$, and the conclusion of the above comparison does not change.
The present method also reaches lower drag and a quasi-steady state earlier than the method of \citeauthor{Ishize2024}
The amplitude of the lift coefficient is also greatly reduced, and its RMS value over $100\le t<250$ is $0.064$, compared with $0.227$ for the uncontrolled flow.

Although both the present control and that of \citeauthor{Ishize2024} are based on a linear latent model, the present control achieves a larger drag reduction.
For the linear model, the input remains below the bound $m_{\max}=1$ throughout the control for all $R$.
Thus, NMPC acts as linear state feedback with a constant gain (Sec.~\ref{sec:nl_gain}), and the use of NMPC itself is not the main source of this difference.
In addition, as described above, the RMS value of the input in the present study is slightly smaller than that of \citeauthor{Ishize2024}; the larger drag reduction is therefore not due to a larger input.
The following differences are considered to contribute.
First, the control vector ${\bm B}$ is identified from the multisine data, which contain the response of the flow at frequencies around the vortex shedding frequency, whereas \citeauthor{Ishize2024} identified the control matrix from flows with constant blowing and suction.
Because the direction of ${\bm B}$ determines the phase of the input relative to the vortex shedding, the identification data affect the control performance through the input phase.
Second, the input weight $R$ is selected by the parametric study in DNS based on the drag (Fig.~\ref{fig:CD_vs_r}), whereas \citeauthor{Ishize2024} selected the control parameters based on the results in the latent space and evaluated the control by the lift fluctuation.
Third, the input is updated every $\Delta t_{\rm s}=0.005$, whereas \citeauthor{Ishize2024} updated the input every $100$ DNS time steps ($\Delta t=0.25$, approximately $1/25$ of the shedding period).
The shorter interval reduces the time delay of the feedback and avoids abrupt changes in the input.

\begin{figure}[t]
	\centering
	\includegraphics[width=0.5\textwidth]{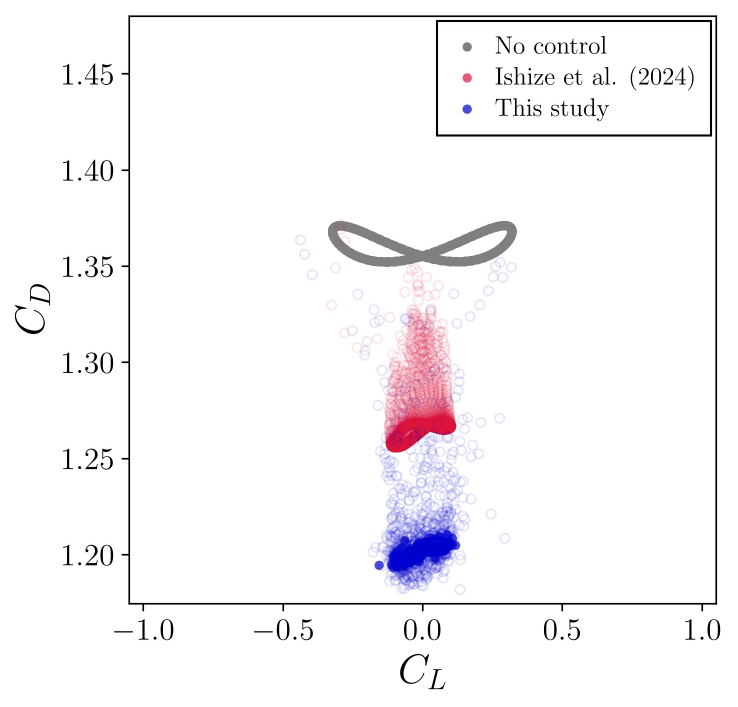}
	\caption{Trajectories in the $C_L$--$C_D$ plane over $0\le t<250$, sampled at intervals of $0.25$. For the controlled cases, filled symbols denote the last $10\%$ of this interval ($225\le t<250$), which is regarded as the quasi-steady state, and open symbols denote the transient ($0\le t<225$). The uncontrolled flow is shown with filled symbols over the entire interval.}
	\label{fig:CDCL_plane}
\end{figure}

Figure~\ref{fig:CDCL_plane} shows the trajectories in the $C_L$--$C_D$ plane.
Open and filled symbols represent the transient and quasi-steady states, respectively.
In the uncontrolled flow, the drag coefficient oscillates at twice the frequency of the lift coefficient, and the trajectory forms a large figure-eight loop at high drag.
With control, the trajectories move toward lower drag, and the range of the lift fluctuation decreases.
In particular, the trajectory of the present study concentrates around $C_D\simeq1.20$, which is lower than that of \citeauthor{Ishize2024}, and the figure-eight structure of the uncontrolled flow is no longer observed.

\subsection{Modification of the flow field by control}
\label{sec:flowfield}
\begin{figure}[t]
	\centering
	\includegraphics[width=0.65\textwidth]{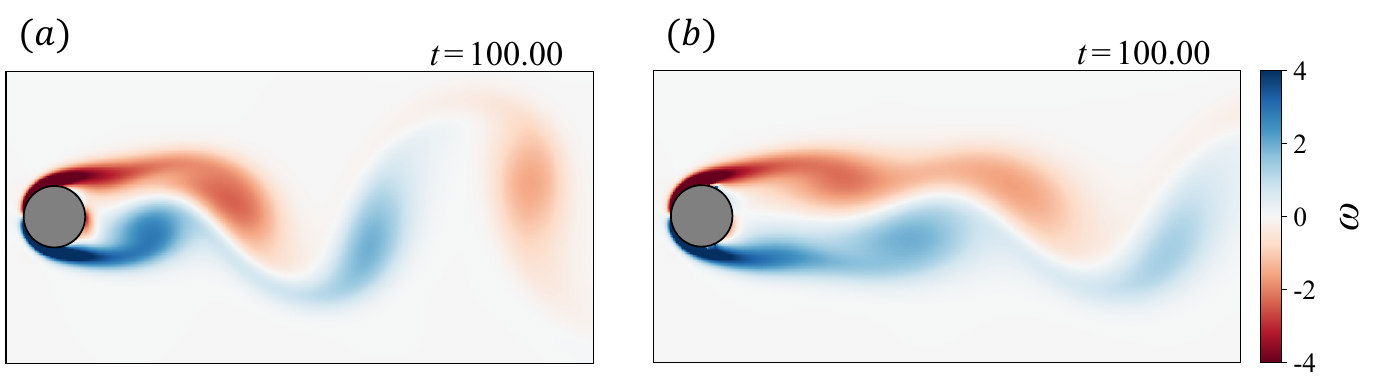}
	\caption{Instantaneous vorticity fields $\omega$ at $t=100$: ($a$) uncontrolled flow and ($b$) present study ($R=210$).}
	\label{fig:flowfield}
\end{figure}
Figure~\ref{fig:flowfield} shows the instantaneous vorticity $\omega$ at $t=100$.
In the uncontrolled flow, the shear layers separating from the upper and lower sides of the cylinder roll up just behind the cylinder.
Positive and negative vortices are shed alternately, and a periodic vortex street is clearly observed.
With the present control, the shear layers extend farther downstream before rolling up.
The shed vortices are also weaker than in the uncontrolled flow, and the wake meanders less.

\begin{figure}[!tb]
	\centering
	\includegraphics[width=\textwidth]{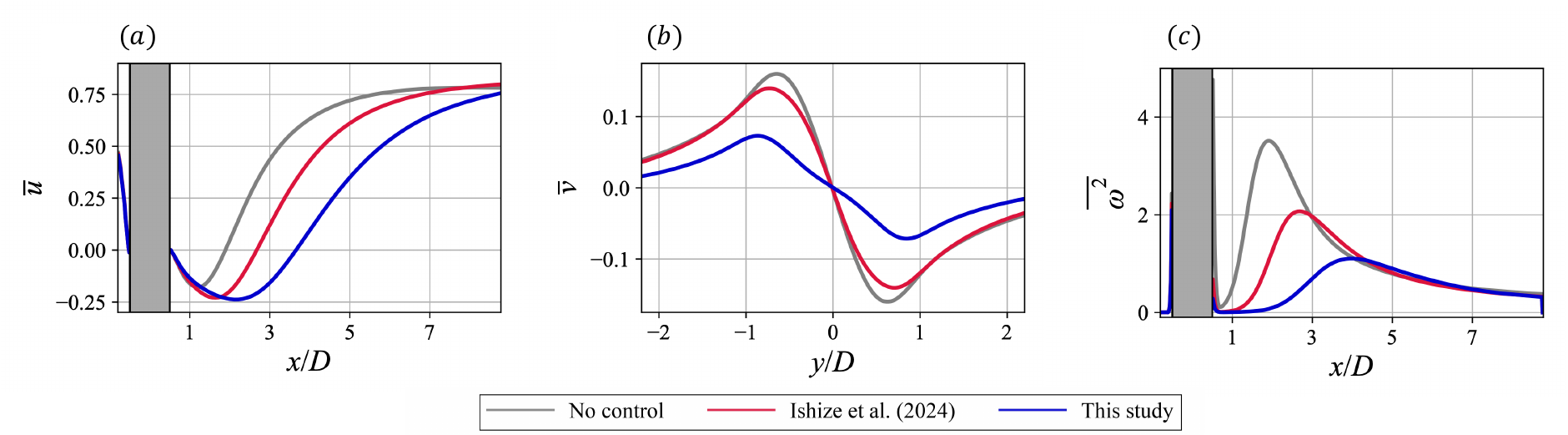}
	\caption{Time-averaged flow statistics: ($a$) mean streamwise velocity $\overline{u}$ on the wake centerline, ($b$) mean transverse velocity $\overline{v}$ at $x/D=2.5$, and ($c$) mean-square vorticity $\overline{\omega^2}$ on the wake centerline. The coordinates are measured from the cylinder center. The statistics are averaged over $100\le t<250$ for all cases.}
	\label{fig:statistics}
\end{figure}

Figure~\ref{fig:statistics} shows ($a$) the mean streamwise velocity $\overline{u}$ on the wake centerline, ($b$) the mean transverse velocity $\overline{v}$ at $x/D=2.5$, and ($c$) the mean-square vorticity $\overline{\omega^2}$ on the wake centerline.
The coordinates $x$ and $y$ are measured from the cylinder center.
In Fig.~\ref{fig:statistics}($a$), the downstream end of the recirculation region, where $\overline{u}<0$, is located at $x/D\simeq1.89$ for the uncontrolled flow, $2.62$ for \citeauthor{Ishize2024}, and $3.65$ for the present study.
The corresponding recirculation lengths, measured from the rear end of the cylinder ($x/D=0.5$), are $1.39$, $2.12$, and $3.15$, respectively.
The present control extends the recirculation length to approximately $2.3$ times that of the uncontrolled flow.
In Fig.~\ref{fig:statistics}($b$), the maximum of $\overline{v}$ is $0.073$ for the present study, which is less than half of that for the uncontrolled flow ($0.161$) and approximately half of that for \citeauthor{Ishize2024} ($0.143$).
This indicates weaker entrainment of fluid from outside toward the centerline.
In Fig.~\ref{fig:statistics}($c$), the mean vorticity on the centerline is almost zero owing to the flow symmetry, and $\overline{\omega^2}$ represents the intensity of the vorticity fluctuations.
Excluding the region near the cylinder surface, the peak of $\overline{\omega^2}$ is $3.53$ at $x/D\simeq1.9$ for the uncontrolled flow, $2.13$ at $x/D\simeq2.6$ for \citeauthor{Ishize2024}, and $1.11$ at $x/D\simeq4.0$ for the present study.
The control reduces the peak to approximately one third and moves the peak location downstream.
These results indicate that the vortex formation region is pushed downstream and that the periodic vortex shedding itself is weakened.
A longer vortex formation region is known to recover the pressure on the rear of the cylinder and to reduce the pressure drag~\citep{Gerrard1966}.
Overall, the present control reduces the drag by suppressing the vortex shedding.

\subsection{Control with the nonlinear model}
\label{sec:nonlinear}

\subsubsection{Identified Stuart--Landau model}
\label{sec:sl_model}
The coefficients of Eq.~\eqref{eq:SL} are identified as $\sigma_l=0.0397$, $\omega_l=0.871$, $\kappa_r=0.0150$, and $\kappa_i=0.0741$.
Because $\sigma_l>0$ and $\kappa_r>0$, the origin (steady flow) is unstable, and the amplitude saturates to a limit cycle with $|z|=\sqrt{\sigma_l/\kappa_r}$.
The angular frequency on the limit cycle, $\omega_l+\kappa_i\sigma_l/\kappa_r\simeq1.07$, corresponds to a frequency of $0.170$, which agrees well with the Strouhal number of the uncontrolled flow, ${\rm St}=0.171$.
Near the origin, the frequency is lower, $\omega_l/2\pi\simeq0.139$, and the model also captures the increase in frequency with amplitude.
This trend is qualitatively consistent with the finding that the frequency obtained from the linear stability analysis of the steady base flow is lower than the actual shedding frequency~\citep{Barkley2006}.
The coefficients of the nonlinear terms are therefore identified in a physically reasonable form.

\subsubsection{Drag reduction}
\label{sec:nl_drag}
Table~\ref{tab:nl_R} summarizes the control performance with the nonlinear Stuart--Landau model for different input weights $R$, together with the best case of the linear model ($R=210$).
For $R=7.5$, both the time-averaged drag coefficient and the RMS value of the lift coefficient over $100\le t<250$ are the smallest, and the results for this case are presented below.
Figure~\ref{fig:nonlinear} shows the time variation of the drag coefficient under control with the identified Stuart--Landau model ($R=7.5$).
The blue and green lines indicate the results with the linear model (Sec.~\ref{sec:control}) and the nonlinear model, respectively, and the star symbols indicate the time $t_{\min}$ at which $C_D$ first reaches its minimum.
With the nonlinear model, the minimum drag coefficient is $C_{D,\min}=1.185$, almost the same as the minimum of $1.182$ with the linear model.
The minimum is reached at $t_{\min}\simeq31$ with the nonlinear model and at $t_{\min}\simeq67$ with the linear model, i.e., the nonlinear model reduces the drag in less than half the time.
After the minimum, however, the drag coefficient increases again and reaches $1.271$ at $t\simeq44$.
The time-averaged drag coefficient over $100\le t<250$ is $1.220$ (a drag reduction of $10.3\%$), which is higher than $1.202$ ($11.7\%$) with the linear model.
\begin{table}[t]
	\centering
	\caption{Control performance with the nonlinear Stuart--Landau model for different input weights $R$ and with the linear model for the best case ($R=210$). The mean drag coefficient $\overline{C}_D$, the drag reduction, and the RMS value of the lift coefficient $C_{L,{\rm rms}}$ are evaluated over $100\le t<250$.}
	\label{tab:nl_R}
	\begin{tabular}{lccccc}
		\toprule
		$R$ & $\overline{C}_D$ & Drag reduction & $C_{L,{\rm rms}}$ & $C_{D,\min}$ & $t_{\min}$ \\
		\midrule
		\multicolumn{6}{l}{Nonlinear model} \\
		$7$ & $1.231$ & $9.5\%$ & $0.086$ & $1.197$ & $30.3$ \\
		$\bm{7.5}$ & $\bm{1.220}$ & $\bm{10.3\%}$ & $\bm{0.078}$ & $\bm{1.185}$ & $\bm{31.3}$ \\
		$8$ & $1.257$ & $7.5\%$ & $0.278$ & $1.178$ & $32.6$ \\
		$9$ & $1.254$ & $7.8\%$ & $0.246$ & $1.187$ & $33.2$ \\
		$10$ & $1.250$ & $8.1\%$ & $0.221$ & $1.195$ & $35.4$ \\
		$11$ & $1.247$ & $8.3\%$ & $0.199$ & $1.206$ & $42.6$ \\
		$12$ & $1.246$ & $8.4\%$ & $0.182$ & $1.215$ & $45.3$ \\
		$13$ & $1.244$ & $8.5\%$ & $0.167$ & $1.222$ & $51.8$ \\
		\midrule
		\multicolumn{6}{l}{Linear model (best case)} \\
		$210$ & $1.202$ & $11.7\%$ & $0.064$ & $1.182$ & $67.3$ \\
		\bottomrule
	\end{tabular}
\end{table}
\begin{figure}[t]
	\centering
	\includegraphics[width=0.85\textwidth]{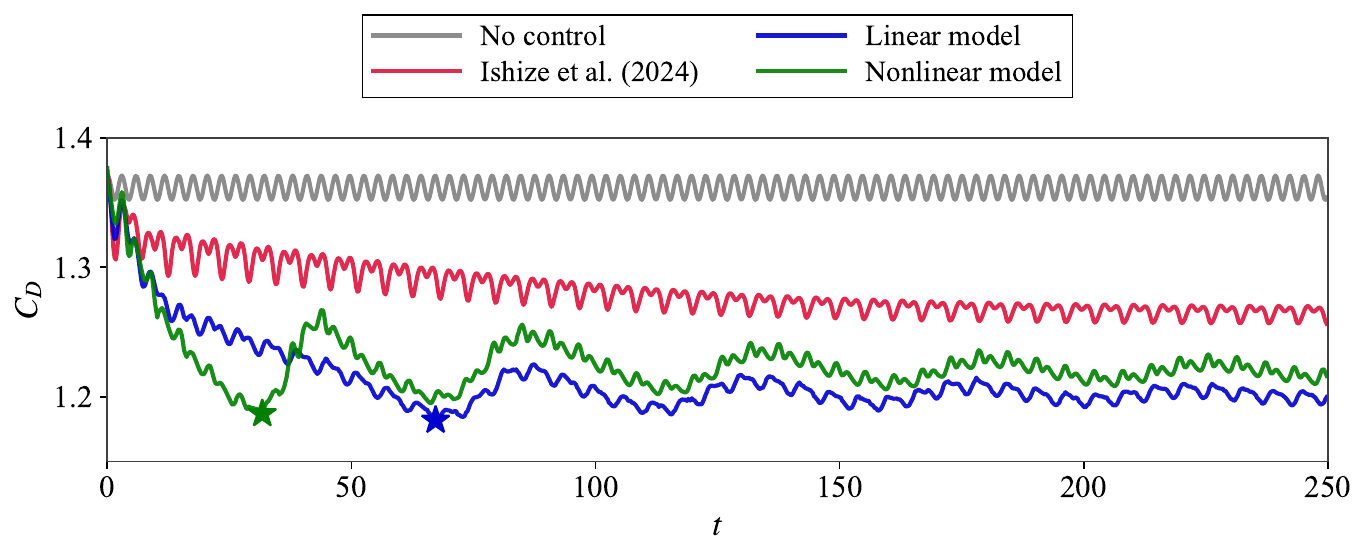}
	\caption{Time variation of the drag coefficient $C_D$ with the linear model ($R=210$) and the nonlinear Stuart--Landau model ($R=7.5$). The star symbols indicate the time at which $C_D$ first reaches its minimum.}
	\label{fig:nonlinear}
\end{figure}

\subsubsection{Effect of the nonlinear feedback}
\label{sec:nl_gain}
\begin{figure}[!tb]
	\centering
	\includegraphics[width=\textwidth]{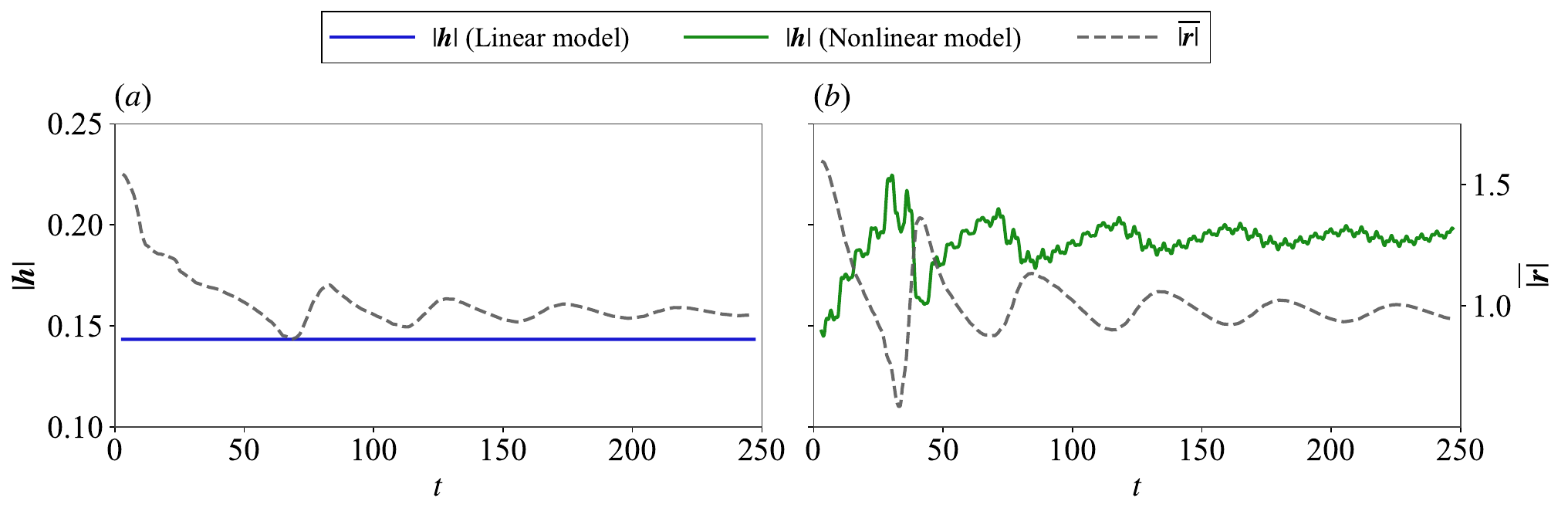}
	\caption{Time variation of the equivalent feedback gain $|{\bm h}|$ (left axis) and the mean amplitude of the latent variables $\overline{|{\bm r}|}$ (right axis) for ($a$) the linear model and ($b$) the nonlinear model. Both quantities are evaluated over a moving window of width $6$.}
	\label{fig:gain_amplitude}
\end{figure}

To clarify why the nonlinear model reaches the drag minimum earlier than the linear model, we analyze the relation between the control input and the latent variables.
Figure~\ref{fig:gain_amplitude} shows the time variation of the equivalent feedback gain $|{\bm h}|$ and the mean amplitude of the latent variables $\overline{|{\bm r}|}$ for ($a$) the linear model and ($b$) the nonlinear model.
Here, ${\bm h}$ is the coefficient vector obtained by fitting the control input with a linear function of the latent variables, $m\simeq{\bm h}^{\mathsf T}{\bm r}$, by least squares in each moving window of width $6$, which corresponds to approximately one shedding period.
The mean amplitude $\overline{|{\bm r}|}$ is the average of $|{\bm r}|$ over the same window.
With the phase of the latent variables, $\theta_{\bm r}=\arg(r_1+ir_2)$, the fitted input can be written as $m\simeq|{\bm h}||{\bm r}|\cos(\theta_{\bm r}-\angle{\bm h})$.
Accordingly, $|{\bm h}|$ represents the gain of the input, and $\angle{\bm h}$ represents the phase of the input relative to the vortex shedding.
Hereafter, $f_{\bm r}=\dot\theta_{\bm r}/2\pi$ is referred to as the frequency of the latent variables.
As shown in Fig.~\ref{fig:gain_amplitude}($a$), $|{\bm h}|=0.143$ and $\angle{\bm h}=-65.6^\circ$ are constant in all windows for the linear model, and the coefficient of determination is $1.00$.
This means that the input is a linear feedback with a fixed gain, independent of the amplitude of the latent variables.
For the nonlinear model, in contrast, $|{\bm h}|$ varies between $0.145$ and $0.225$ from window to window, and has a strong negative correlation with the mean amplitude $\overline{|{\bm r}|}$ (correlation coefficient of $-0.93$; Fig.~\ref{fig:gain_amplitude}($b$)).
In other words, the gain is lowered when the vortex shedding amplitude is large and raised when the amplitude is small.
Unlike the gain, the phase of the input, $\angle{\bm h}$, remains almost constant between $-38.6^\circ$ and $-32.6^\circ$, and shows no correlation with the amplitude (correlation coefficient of $-0.05$).
In addition, the frequency of the input almost coincides with that of the latent variables in each window.
In this way, NMPC with the nonlinear model adjusts the magnitude of the input according to the amplitude, while keeping the phase of the input relative to the vortex shedding constant.

\begin{figure}[!tb]
	\centering
	\includegraphics[width=0.95\textwidth]{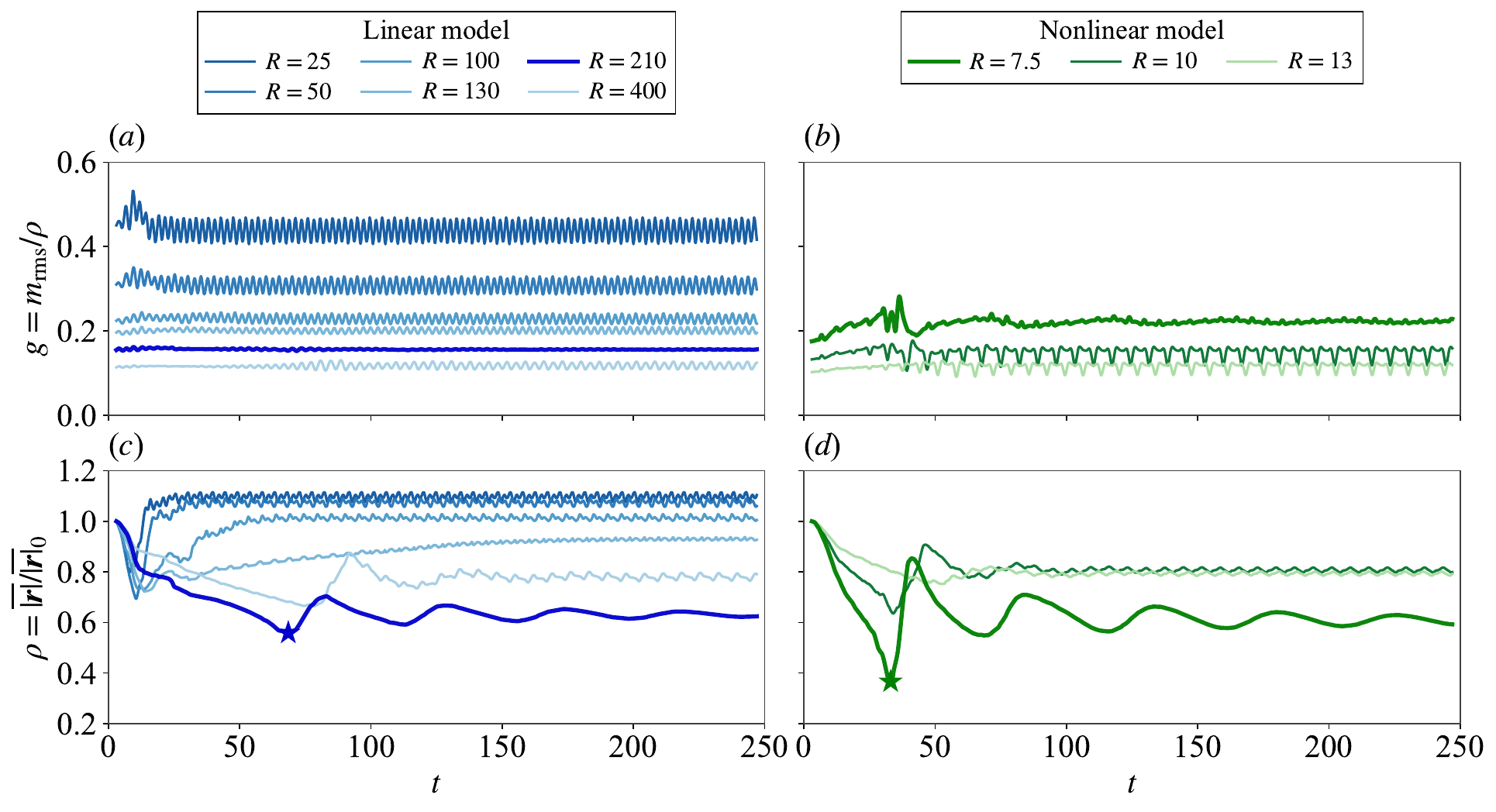}
	\caption{Time variation of ($a$, $b$) the input magnitude per normalized amplitude of the latent variables, $g=m_{\rm rms}/\rho$, and ($c$, $d$) the normalized amplitude of the latent variables, $\rho=\overline{|{\bm r}|}/\overline{|{\bm r}|}_0$, for ($a$, $c$) the linear model and ($b$, $d$) the nonlinear model. The star symbols indicate the minimum of $\rho$.}
	\label{fig:effective_gain}
\end{figure}

Because the latent coordinates differ between the two models, the values of $|{\bm h}|$ cannot be compared directly between the models.
Figure~\ref{fig:effective_gain} shows the time variation of two quantities.
The first is the normalized amplitude $\rho=\overline{|{\bm r}|}/\overline{|{\bm r}|}_0$, where $\overline{|{\bm r}|}_0$ is the mean amplitude just after the start of control ($0\le t<6$).
The second is the input magnitude per normalized amplitude, $g=m_{\rm rms}/\rho$, where $m_{\rm rms}$ is the RMS value of the input applied to the DNS.
Both quantities are computed with the same moving window of width $6$.
As shown in Fig.~\ref{fig:effective_gain}($a$), $g$ for the linear model is almost constant and is determined by $R$: $g\approx0.45$, $0.31$, $0.23$, $0.20$, $0.16$, and $0.12$ for $R=25$, $50$, $100$, $130$, $210$, and $400$, respectively.
As shown in Fig.~\ref{fig:effective_gain}($c$), for $R\le130$, where $g$ is large, $\rho$ decreases temporarily to $0.69$--$0.80$ after the start of control, but then increases to $0.87$--$1.1$; in these cases, the drag is not sufficiently reduced (Fig.~\ref{fig:CD_vs_r}).
For the linear model, the input is proportional to the amplitude of the latent variables.
Hence, a large gain continues to be applied from the state with fully developed vortex shedding, which presumably excites the vortex shedding instead of suppressing it.
For the nonlinear model ($R=7.5$), in contrast, $g$ just after the start of control is approximately $0.18$, which lies between the values for $R=130$ and $210$ of the linear model (Fig.~\ref{fig:effective_gain}($b$)).
The value of $g$ increases as the amplitude decreases, and reaches approximately $0.25$ at $t\simeq33$, where the amplitude is minimal; this value is comparable to that for $R=100$ of the linear model.
In other words, the nonlinear model applies a gain of a magnitude that failed to reduce the drag with the linear model, but only after the vortex shedding amplitude has decreased.
As a result, the normalized amplitude decreases to $\rho=0.37$ at $t\simeq33$, which is smaller than the minimum of $0.56$ ($t\simeq69$) for the linear model with $R=210$ and is reached earlier (Fig.~\ref{fig:effective_gain}($c$) and ($d$)).

The same gain can therefore have very different effects depending on whether the gain is applied to fully developed vortex shedding or after the amplitude has decreased.
With the nonlinear model, NMPC avoids exciting the vortex shedding by keeping the gain low when the amplitude is large, and suppresses the vortex shedding more strongly by raising the gain as the amplitude decreases.
This gain adjustment is likely the reason why the nonlinear model reaches the drag minimum earlier than the linear model.

\subsubsection{Error in the predicted frequency and its origin}
\label{sec:nl_freq}
\begin{figure}[b]
	\centering
	\includegraphics[width=\textwidth]{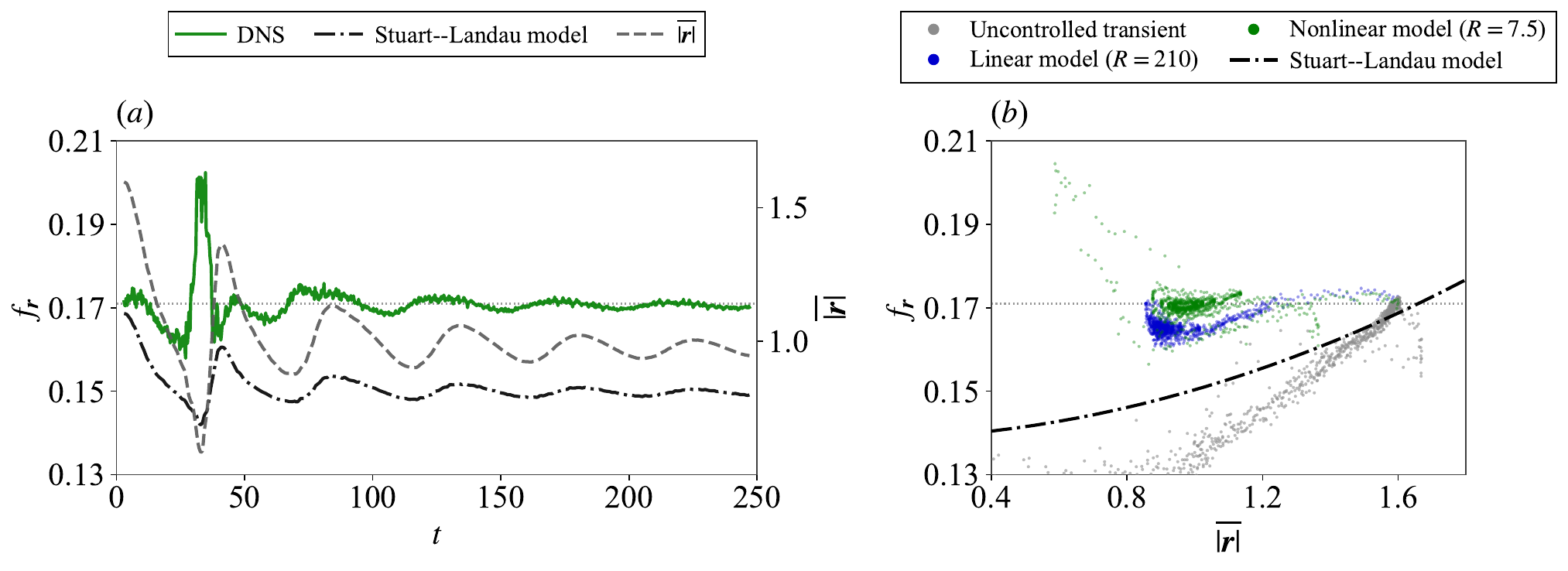}
	\caption{($a$) Time variation of the frequency $f_{\bm r}$ of the latent variables in the actual flow controlled with the nonlinear model ($R=7.5$) and that predicted by the Stuart--Landau model (left axis). The dashed line indicates the mean amplitude of the latent variables $\overline{|{\bm r}|}$ (right axis). ($b$) Frequency $f_{\bm r}$ against the mean amplitude $\overline{|{\bm r}|}$ for the uncontrolled transient flows and the flows controlled with the linear model ($R=210$) and the nonlinear model ($R=7.5$). The dash-dotted line indicates the frequency of the Stuart--Landau model without input, $(\omega_l+\kappa_i|z|^2)/2\pi$. The dotted lines indicate ${\rm St}=0.171$.}
	\label{fig:model_frequency}
\end{figure}
To clarify why the drag coefficient increases again after reaching its minimum, we examine whether the frequency of the latent variables predicted by the model agrees with that in the actual flow.
Figure~\ref{fig:model_frequency}($a$) shows the time variation of the frequency of the latent variables in the flow controlled with the nonlinear model ($R=7.5$), together with the frequency predicted by the model.
The predicted frequency is obtained by substituting the latent variables ${\bm r}$ and the input $m$ at each time into Eq.~\eqref{eq:SL}, which gives the predicted rate of change of the phase, $\dot\theta_{\bm r}=(r_1\dot r_2-r_2\dot r_1)/|{\bm r}|^2$, and then converting this rate as $f_{\bm r}=\dot\theta_{\bm r}/2\pi$.
The frequency in the controlled flow is computed from the phase $\theta_{\bm r}$ of the latent variables.
Both frequencies are averaged over the same moving window of width $6$.
As shown in Fig.~\ref{fig:model_frequency}($a$), the predicted frequency varies with the amplitude between $0.142$ and $0.169$, because the frequency of the model increases with the amplitude ($\kappa_i>0$).
In the DNS, in contrast, the frequency varies between $0.158$ and $0.202$, and is only weakly correlated with the amplitude (correlation coefficient of $-0.30$).
The frequency remains close to that of the uncontrolled flow (${\rm St}=0.171$) even when the control reduces the vortex shedding amplitude.
The relation between the amplitude and the frequency identified by the model is thus not observed in the controlled flow.
As a result, the model underestimates the frequency by approximately $12\%$ on average, which corresponds to a phase error of approximately $43^\circ$ over the prediction horizon $T_{\rm f}=6$.
Moreover, because the predicted frequency is lower for smaller amplitudes, this error grows as the control reduces the vortex shedding amplitude.
At $t\simeq33$, where the amplitude is minimal, the model predicts a frequency of $0.142$, whereas the DNS gives $0.201$.
Because NMPC determines the input from the latent variables predicted over the horizon, this phase error may be one reason why the control effect is not maintained after the drag reaches its minimum.

One possible cause of this frequency mismatch is that the dynamics differ between the uncontrolled transient flow and the controlled flow, even at the same amplitude.
Figure~\ref{fig:model_frequency}($b$) shows the relation between the frequency of the latent variables and the mean amplitude for the uncontrolled transient flows and for the flows controlled with the linear model ($R=210$) and the nonlinear model ($R=7.5$).
All flows are mapped onto the latent space of the nonlinear model, and the dash-dotted line indicates the frequency $(\omega_l+\kappa_i|z|^2)/2\pi$ given by the input-free terms of Eq.~\eqref{eq:SL}.
In the uncontrolled transient flows, the frequency increases with the amplitude, and the Stuart--Landau model captures this trend.
In the controlled flows, by contrast, the frequency remains close to ${\rm St}=0.171$ even when the amplitude decreases.
Averaged over $0.8\le\overline{|{\bm r}|}<1.2$, the frequency is $0.132$--$0.141$ for the uncontrolled transient flows, $0.165$--$0.166$ for the flow controlled with the linear model, and $0.170$--$0.171$ for the flow controlled with the nonlinear model.
Even at the same amplitude, the uncontrolled transient flows and the controlled flows have different frequencies.
The prediction of the Stuart--Landau model, $0.148$--$0.153$, lies between these values.
This is presumably because a single model, in which the frequency is determined by the amplitude alone, is fitted to training data that contain both the transient flows and the controlled flows.

The transient flows show lower frequencies than the controlled flows at the same amplitude.
Adding more transient data would therefore shift the predicted frequency further downward, and would not resolve the mismatch with the controlled flow.
Rather, the dynamics themselves are considered to differ between the uncontrolled transient flow and the controlled flow, even at the same amplitude.
In Eq.~\eqref{eq:SL}, the frequency is a function of the amplitude $|z|$ alone.
This form relies on the assumption, valid for the uncontrolled flow, that the deformation of the mean flow is slaved to the vortex shedding amplitude (Sec.~\ref{sec:nonlinear_method}).
Blowing and suction, however, act directly on the shear layers near the separation points, and can deform the mean flow independently of the vortex shedding amplitude.
In that case, the mean-flow deformation becomes a degree of freedom independent of the amplitude, and the mean flow, and hence the frequency, can differ even at the same amplitude.
Accordingly, the structure of Eq.~\eqref{eq:SL} itself, in which the frequency is determined by the amplitude alone, is considered unsuitable for the controlled flow.

Incorporating the dynamics of the controlled flow into the model in advance is, however, inherently difficult.
First, a flow in which the control works effectively is obtained only after the control law is applied, and is not available as training data before the control law is designed.
Second, the dynamics of the controlled flow depend on the applied control law.
In fact, even at the same amplitude, the frequency differs between the flow under NMPC with the linear model ($0.165$--$0.166$) and that with the nonlinear model ($0.170$--$0.171$).
Consequently, designing a control law requires a model of the controlled flow, whereas obtaining such a model requires the control law; these two requirements depend on each other.

In sum, NMPC with the nonlinear model achieves early drag reduction by adjusting the input according to the amplitude of the latent variables.
To maintain this effect, however, the model needs to incorporate the dynamics that change under control.

\section{Conclusions}
\label{sec:conclusions}
We proposed a data-driven control framework that combines Isomap, sparse identification of nonlinear dynamics with control (SINDYc), and nonlinear model predictive control (NMPC).
The framework was applied to blowing and suction control of the two-dimensional flow around a circular cylinder at ${\rm Re}_D=100$.
First, Isomap with the input included in the distance was applied to velocity fields obtained by direct numerical simulation (DNS) under a multisine input.
The time evolution of the flow associated with the vortex shedding was represented as a nearly circular closed orbit in the two-dimensional latent space.
States with lower drag were located closer to the origin, which indicates that driving the latent variables toward the origin corresponds to drag reduction.
Next, SINDYc was applied with term selection by adaptive Lasso and least-squares re-estimation of the coefficients.
Although polynomials of various degrees were included as candidates, a linear model representing a rotation was identified, and the rotation frequency of $0.166$ agreed well with the Strouhal number of the uncontrolled flow, ${\rm St}=0.171$.
Feedback control by NMPC with this linear model reduced the time-averaged drag coefficient by $11.7\%$, which exceeds the reduction of $6.6\%$ in the previous study by \citet{Ishize2024}.
The recirculation region was extended to approximately $2.3$ times that of the uncontrolled flow, and the peak of the vorticity fluctuation was reduced to approximately one third.
These changes in the flow statistics indicate that the control reduced the drag by suppressing the vortex shedding itself.

When a Stuart--Landau-type nonlinear model identified from an enlarged training dataset was used, NMPC reached a minimum drag comparable to that with the linear model at an earlier time.
The drag then increased again, and the time-averaged drag reduction was $10.3\%$.
Analysis of the input and the flow during control showed that NMPC with the nonlinear model adjusted the input gain according to the vortex shedding amplitude.
However, the amplitude-dependent change in frequency predicted by the model was not observed in the controlled flow, and the frequency differed between the uncontrolled transient flow and the controlled flow even at the same amplitude.

These results show that NMPC with the compact latent-space models obtained by Isomap and SINDYc provides a data-driven control law that achieves a larger drag reduction than the previous study.
The results with the nonlinear model, however, show the difficulty of identifying the dynamics of the controlled flow only from data obtained before control.
Future work will examine an iterative approach in which the model is updated with data obtained during control and the control law is redesigned.
Because the proposed framework relies on data-driven model identification, such an approach is expected to be feasible in terms of computational cost.
The framework will also be applied to more complex flows with stronger nonlinearity to further evaluate its effectiveness.

\section*{Acknowledgments}
This work was supported through JSPS KAKENHI (Grant No.~21H05007 and No.~26K21736) by Japan Society for the Promotion of Science.

\section*{Data availability}
The data that support the findings of this study are available from the corresponding author upon reasonable request.

\appendix
\section{Effect of the degree of the polynomial library}
\label{app:degree}
\begin{figure}[!b]
	\centering
	\includegraphics[width=0.9\textwidth]{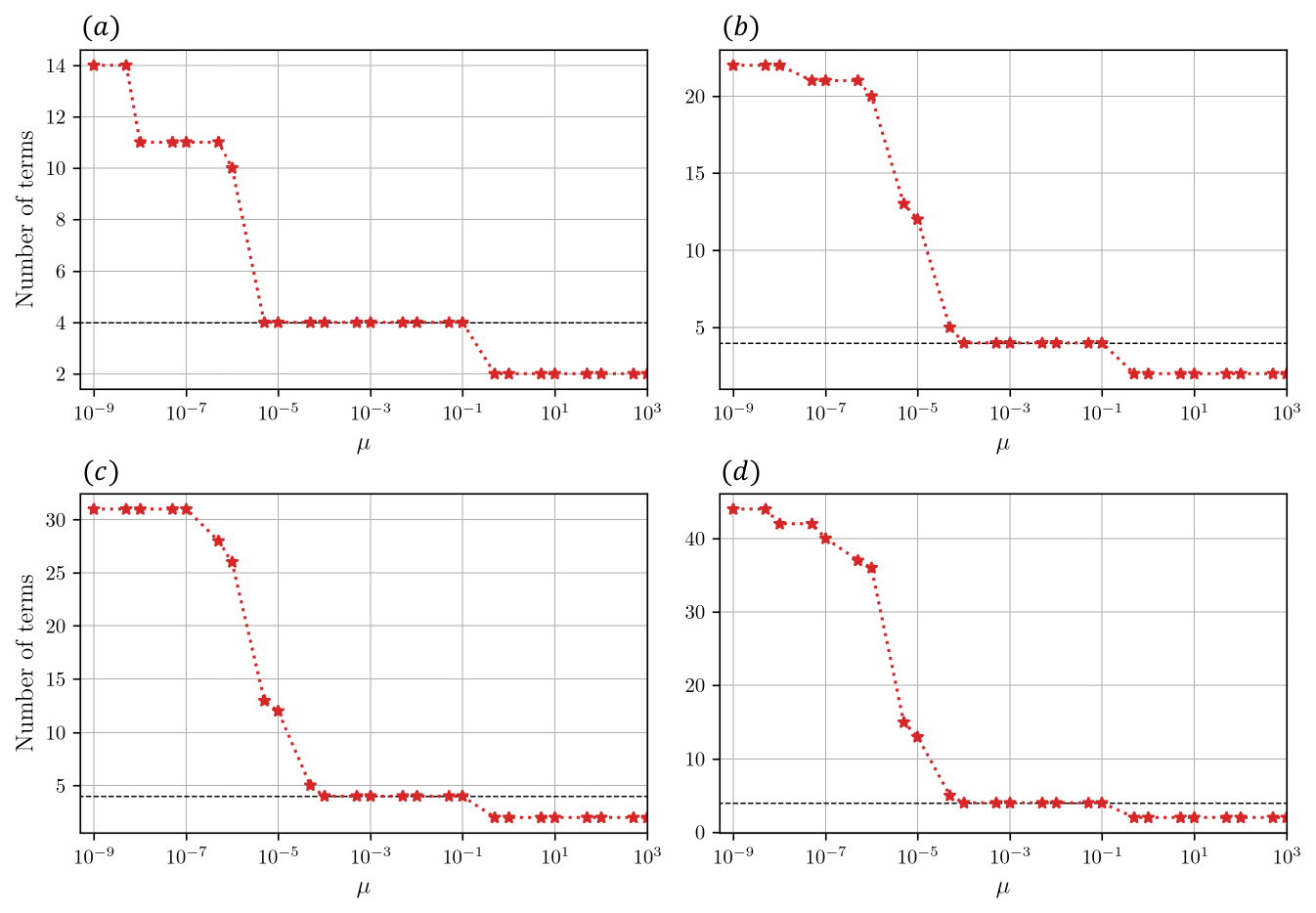}
	\caption{Number of terms selected by adaptive Lasso against the regularization parameter $\mu$ for polynomial libraries of maximum degree ($a$) $d=2$, ($b$) $d=3$ (used in this study), ($c$) $d=4$, and ($d$) $d=5$. The dashed lines indicate four terms.}
	\label{fig:app_alasso_terms}
\end{figure}
In Sec.~\ref{sec:sindyc}, the library consists of polynomials of the latent variables up to third order and the linear term of the input.
Here, the maximum polynomial degree $d$ is varied as $2$, $3$, $4$, and $5$, and the terms selected by adaptive Lasso are examined.

For a maximum degree $d$, the library of each equation consists of $(d+1)(d+2)/2$ polynomial terms, including the constant term, and the input term $m$, i.e., $(d+1)(d+2)/2+1$ terms in total.
The total number of candidate functions in the two equations for $\dot r_1$ and $\dot r_2$ is twice this number, i.e., $14$, $22$, $32$, and $44$ for $d=2$, $3$, $4$, and $5$, respectively.
The other conditions are the same as in Sec.~\ref{sec:sindyc}.

Figure~\ref{fig:app_alasso_terms} shows the total number of selected terms against the regularization parameter $\mu$ for each degree.
For all degrees, almost all candidate functions are selected for small $\mu$.
As $\mu$ increases, the number of terms decreases and remains four for $10^{-4}\le\mu\le10^{-1}$.
These four terms are common to all degrees: $r_2$ and $m$ in the equation for $\dot r_1$, and $r_1$ and $m$ in the equation for $\dot r_2$.
For $\mu\ge5\times10^{-1}$, all state terms are removed, and only the two input terms, which are excluded from the regularization, remain.
Thus, for $10^{-4}\le\mu\le10^{-1}$, no terms of second or higher order are selected for any degree, and the identified linear model~\eqref{eq:SINDy_Isomap} does not depend on the choice of the polynomial degree.

\FloatBarrier

\bibliographystyle{unsrtnat}
\bibliography{refs}

\end{document}